\documentclass[acmtog]{acmart}

\setcopyright{none}
\renewcommand\footnotetextcopyrightpermission[1]{}
\makeatletter
\@ifundefined{ACM@mk@linecount}{}{%
  \patchcmd{\ACM@mk@linecount}{\color{red}}{\color{black!40}}{}{}%
  \patchcmd{\ACM@mk@linecount}{\color{red}}{\color{black!40}}{}{}}
\renewcommand{\NAT@spacechar}{~}
\makeatother

\usepackage{tabularx,array}
\usepackage{multirow}
\usepackage{algorithm}
\usepackage[noend]{algpseudocode}
\usepackage{enumitem}
\usepackage{fontawesome5}
\usepackage{tikz}
\usepackage{wrapfig}
\usepackage{stfloats}%
\usetikzlibrary{calc,positioning,arrows.meta,shapes,fit,backgrounds,decorations.pathreplacing}
\usepackage{pgfplots}
\pgfplotsset{compat=1.18}

\DeclareRobustCommand{\fF}{\tikz[baseline=-0.2ex,line width=0.45pt,line join=round]{\draw (0,0)--(0.62em,0)--(0.86em,0.52em)--(0.24em,0.52em)--cycle;}}
\DeclareRobustCommand{\fA}{\tikz[baseline=-0.2ex,line width=0.45pt]{\draw (0,0.04em)--(0,0.5em) (0.5em,0.04em)--(0.5em,0.5em); \draw (0.25em,0.5em) ellipse [x radius=0.25em,y radius=0.1em]; \draw (0,0.04em) arc [start angle=180,end angle=360,x radius=0.25em,y radius=0.1em]; \draw[line width=0.3pt,dash pattern=on 0.9pt off 0.6pt] (0.25em,-0.2em)--(0.25em,0.76em);}}
\DeclareRobustCommand{\fS}{\tikz[baseline=-0.2ex,line width=0.45pt]{\draw plot[smooth cycle,tension=0.9] coordinates {(0,0.1em) (0.3em,-0.04em) (0.78em,0.12em) (0.84em,0.5em) (0.5em,0.42em) (0.14em,0.56em)};}}

\makeatletter
\renewcommand\paragraph{\def\@toclevel{4}%
  \@startsection{paragraph}{4}{\z@}%
  {-.5\baselineskip \@plus -2\p@ \@minus -.2\p@}%
  {-3.5\p@}%
  {\ACM@NRadjust{\normalfont\bfseries\@adddotafter}}}
\let\ACM@origparagraph\paragraph
\makeatother

\makeatletter
\AtBeginDocument{%
  \let\TC@psfirst\ps@firstpagestyle
  \def\ps@firstpagestyle{\TC@psfirst\fancyfoot{}}%
  \let\TC@psstd\ps@standardpagestyle
  \def\ps@standardpagestyle{\TC@psstd\fancyfoot{}}%
  \pagestyle{standardpagestyle}}
\makeatother

\usepackage{listings}

\usepackage[nolist]{acronym}
\acrodef{brep}[B-rep]{Boundary Representation}
\acrodef{frep}[F-rep]{Function Representation}
\acrodef{csg}[CSG]{Constructive Solid Geometry}
\acrodef{sdf}[SDF]{Signed Distance Field}
\acrodef{dsl}[DSL]{Domain-Specific Language}
\acrodef{dmc}[DMC]{Dual Marching Cubes}
\acrodef{dc}[DC]{Dual Contouring}
\acrodef{sqp}[SQP]{Sequential Quadratic Programming}
\definecolor{codeInk}{HTML}{222222}\definecolor{codeBlue}{HTML}{1D50AE}\definecolor{codeRed}{HTML}{BB0000}
\colorlet{codeBg}{black!4}%
\definecolor{codeNum}{HTML}{B0B0B0}\definecolor{codeDim}{HTML}{8C8C8C}
\lstdefinestyle{tcad}{
  basicstyle=\fontfamily{PTMono-TLF}\fontsize{7}{8.6}\selectfont\color{codeInk},
  columns=fixed, basewidth=0.6em, keepspaces=true, showstringspaces=false, upquote=true,
  numbers=left, numberstyle=\color{codeNum}, numbersep=6pt, xleftmargin=10pt,
  backgroundcolor=\color{codeBg}, frame=single, rulecolor=\color{codeBg}, framerule=0pt,
  framexleftmargin=12pt, framexrightmargin=2pt, framextopmargin=2pt, framexbottommargin=2pt,
  alsoletter={\$}, sensitive=true, morecomment=[l]{\#},
  keywordstyle=[1]\bfseries\color{codeBlue}, keywordstyle=[2]\bfseries\color{codeInk},
  emphstyle=\bfseries\color{codeRed}, commentstyle=\color{codeDim},
  aboveskip=3pt, belowskip=3pt}
\lstdefinelanguage{tcadyaml}{
  morekeywords=[1]{type,size,radius,center,shape,translate_by,bodies,clearance,resolution,path,face_a,face_b},
  morekeywords=[2]{params,shapes,output,paths,constraints,a,b,slide,b_on_a,b_clear,b_passes},
  emph={b_z,b_x,\$b_z,\$b_x}}
\lstdefinelanguage{tcadpy}{
  morekeywords=[1]{load_from_yaml,with_params,evaluate_constraints,evaluate_interferences,backward,grad,
    mesh,volume_mesh,feature_mesh,ray_cast},
  emph={b_z,b_x}, morestring=[b]'}
\makeatletter\newcommand{\tcodefs}{\dimexpr 0.8333\dimexpr\f@size pt\relax\relax}\makeatother%
\lstdefinestyle{tcadinline}{style=tcad, basicstyle=\fontfamily{PTMono-TLF}\fontsize{\tcodefs}{\tcodefs}\selectfont\color{codeInk},
  numbers=none, frame=none, backgroundcolor={}, xleftmargin=0pt, breaklines=false}
\newsavebox{\tcodebox}
\newcommand{\tcode}{\leavevmode\begingroup\catcode`\_=12 \tcodeaux}
\newcommand{\tcodeaux}[1]{\sbox{\tcodebox}{\lstinline[style=tcadinline, language=tcadpy]{#1}}%
  {\setlength{\fboxsep}{1pt}\smash{\colorbox{codeBg}{\vphantom{(gy}\usebox{\tcodebox}}}\vphantom{x}}\endgroup}
\newsavebox{\tcodesnip}%
\newlength{\codeabove}
\newcommand{\codefile}[1]{\par\noindent{\fontfamily{PTMono-TLF}\fontsize{7}{9}\selectfont\color{codeDim}#1}\par}

\definecolor{notered}{HTML}{99403D}
\definecolor{noteblue}{HTML}{3F6797}
\definecolor{lightblue}{HTML}{4F81BD}
\definecolor{notepurple}{HTML}{665081}
\definecolor{refgray}{HTML}{A7A7A7}

\newcommand{\nsection}[2][]{\refstepcounter{section}%
  \if\relax\detokenize{#1}\relax\section*{\thesection\ #2}%
  \else\section*{\textcolor{#1}{\thesection\ #2}}\fi}
\newcommand{\nsubsection}[2][]{\refstepcounter{subsection}%
  \if\relax\detokenize{#1}\relax\subsection*{\thesubsection\ #2}%
  \else\subsection*{\textcolor{#1}{\thesubsection\ #2}}\fi}

\newcommand{\projlink}[2]{\href{#1}{\textcolor{ACMBlue}{\nolinkurl{#2}}}}
\newlength{\projiconw}%
\newcommand{\projitem}[4]{\href{#3}{\makebox[1.4em][l]{\settowidth{\projiconw}{\Large\faGithub}\makebox[\projiconw][c]{\raisebox{-0.1ex}{\Large #1}}}\textbf{#2:}\ \nolinkurl{#4}}}

\algrenewcommand\algorithmicrequire{\textbf{Input:}}
\algrenewcommand\algorithmicensure{\textbf{Output:}}

\begin{document}

\title[Preprint, December 22, 2026]{TorchCAD: A Differentiable Implicit Geometry Kernel}

\author{Tim Aebersold}
\email{taebersold@ethz.ch}
\affiliation[obeypunctuation=true]{%
  \institution{ETH Zürich}
  \country{\relax}}

\author{Gerhard Bräunlich}
\email{gerhard.braeunlich@id.ethz.ch}
\affiliation[obeypunctuation=true]{%
  \institution{ETH Zürich}
  \country{\relax}}

\author{Mark Fuge}
\email{mafuge@ethz.ch}
\affiliation[obeypunctuation=true]{%
  \institution{ETH Zürich}
  \country{\relax}}

\authorsaddresses{Contact: Tim Aebersold (\href{mailto:taebersold@ethz.ch}{taebersold@ethz.ch}), Gerhard Bräunlich (\href{mailto:gerhard.braeunlich@id.ethz.ch}{gerhard.braeunlich@id.ethz.ch}), Mark Fuge (\href{mailto:mafuge@ethz.ch}{mafuge@ethz.ch}), ETH Zürich}

\begin{abstract}
CAD is indispensable in engineering and is used, among other things, for interference checks between bodies, face-to-face assembly constraints, tolerance stack-ups, and to export meshes to simulation tools. No current CAD kernel natively provides these capabilities in a differentiable manner, so modern machine learning and optimization pipelines must treat CAD as a black-box evaluator. This is due to the underlying geometry representation: \acs{brep} stores faces and edges but does not lend itself well to automatic differentiation, while \acs{frep} is differentiable and parallelizable but lacks referenceable faces and edges which are crucial in engineering. We present TorchCAD, a code-driven, GPU-accelerated \acs{frep} kernel that identifies faces and edges by tracing their descent in the \acs{csg} tree with a continuous, differentiable metric. It provides differentiable face-to-face constraints, mesh extraction with sharp edges and persistent face and edge labels, and solid-to-solid interference checking.
\end{abstract}

\begin{teaserfigure}
  \centering
  \makebox[\textwidth][l]{\large\projitem{\faGithub}{GitHub}{https://github.com/IDEALLab/TorchCAD}{github.com/IDEALLab/TorchCAD}}\\[2pt]
  \makebox[\textwidth][l]{\large\projitem{\scalebox{0.85}{\faIcon[regular]{bookmark}}}{Documentation}{https://torchcad.ideal.ethz.ch/}{torchcad.ideal.ethz.ch/}}\\[10pt]
  \includegraphics[width=\textwidth]{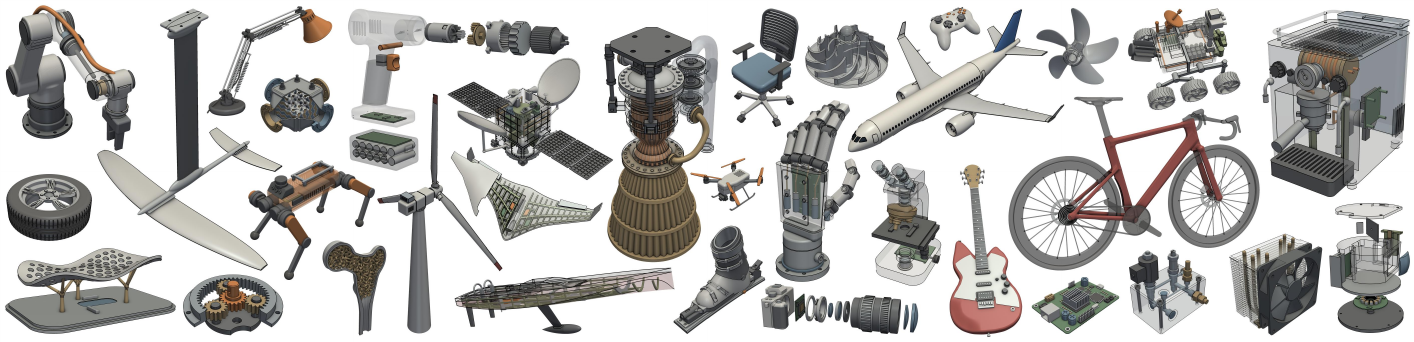}
  \caption{Gallery of Assemblies created with Claude Opus 5.5 in TorchCAD.}
  \label{fig:teaser}
\end{teaserfigure}

\maketitle
\begingroup\makeatletter\let\@makefnmark\relax\let\@thefnmark\relax\let\@makefntext\noindent
\footnotetextauthorsaddresses{\parbox[t]{\columnwidth}{\vspace{1pt}\textbf{Disclaimer:} This is a preprint and not peer-reviewed yet. We plan to release a version with more thorough experimental evaluation at a later date.}}%
\makeatother\endgroup
\renewcommand{\shortauthors}{Preprint, December 22, 2026}

\nsection{Introduction}\label{sec:intro}

With the advent of gradient-based optimization and machine learning, a significant capability gap has emerged. No current CAD kernel with engineering-grade capabilities, which hinge on referenceable edges and faces, is robustly differentiable. Instead, this disconnect is bridged by using CAD kernels as black-box evaluators, \textit{e.g.}, in reinforcement learning or for data generation.

We believe a major reason for this gap is the geometry representation itself. While \ac{brep} natively stores faces and edges that are crucial in drawings, dimensioning, tool paths, tolerancing and assembly mates, it does not lend itself well to automatic differentiation due to its discrete, path-dependent nature. Additionally, references to faces and edges tend to be brittle under parameter changes, making \ac{brep} ill-suited for optimization (we will refer to this later as the \textit{persistent naming problem}).

On the other hand, \ac{frep} lends itself well to GPU parallelization and automatic differentiation. It has been adopted widely in graphics, topology optimization and learning. But, in CAD for engineering, it is used as a niche complement to \acp{brep} at best partly because, historically, \ac{frep} kernels lack face and edge features altogether.

However! This does not mean that identifying faces is \textit{inherently} impossible in \ac{frep}! In \ac{frep}, solids are typically constructed as \ac{csg}. In \ac{csg}, the idea of identifying faces on the solid by the leaf they descend from has been around since 1989~\cite{rossignac1989active}. More recently, this idea has also been used in neural implicits~\cite{guo2022nhrep}. Yet, after almost 40 years, no general-purpose \ac{frep} kernel (that we know of) uses this idea to provide the features that engineers rely on.

\paragraph{Core Insight} We build on the same idea as \citet{rossignac1989active}. A \ac{csg} tree allows us to trace, for any point on a solid's surface, which leaf that surface descends from. However, our insight is that, instead of a discrete label, one can formulate this as a continuous, differentiable metric. We will later call this metric the \textit{winning margin}, which enables our first two contributions.

\paragraph{Contributions} We publish TorchCAD, a code-driven geometry kernel. TorchCAD is differentiable, can process multiple geometries in parallel, and has referenceable faces and edges with these core features:

\begin{enumerate}
  \item Differentiable residuals for face-to-face constraints (\textit{e.g.}, touch, distance, parallel, angle, coaxial, \dots), with robust face selection based on the \ac{csg} tree.
  \item Differentiable mesh extraction which resolves edges sharply and labels faces and edges by the leaves they descend from. These labels persist under parameter and topology changes.
  \item A differentiable metric for solid-to-solid interference that combines an octree-based overlap volume with a deepest-point search to resolve small interference.
\end{enumerate}

We demonstrate each contribution in one case study: face-to-face constraints in the optimization of a tolerance stack-up (Section~\ref{sec:cs-tolerancing}), feature meshing in adjoint optimization under topology changes (Section~\ref{sec:cs-simulators}), and interference checking in the co-design of a part for robotic assembly (Section~\ref{sec:cs-robot}).

\nsection{Related Work}\label{sec:related}

To provide some context, we now review \ac{brep} and \ac{frep} kernels with a focus on differentiability and the handling of face and edge features. We then briefly turn to code-driven CAD and the requirements it imposes on CAD kernels.

\nsubsection{B-Rep Geometry Kernels}\label{sec:related-brep}

\acf{brep} is the standard geometry representation in industrial CAD~\cite{hoffmann1996roadmap} (\textit{e.g.}, Parasolid~\cite{siemens2026parasolid}, ACIS~\cite{spatial2026acis}) and in open-source kernels (\textit{e.g.}, CadQuery’s and build123d’s OCCT~\cite{cadquery2026cadquery,maitland2026build123d,opencascade2026occt}). \ac{brep} has been particularly successful in the past 40 years in part because it natively stores faces and edges. These are needed in drawings, dimensions, tool paths~\cite{rossignac1999solid}, tolerancing~\cite{requicha1983tolerancing} and assembly mates~\cite{willis2022joinable}, all of which are human-intuitive to reference when faces and edges are explicitly selectable~\cite{shapiro2002solid}.

\paragraph{Differentiation of B-Rep Geometry} None of the established \ac{brep} kernels support automatic differentiation. As a workaround, finite differences have been used to pair legacy \ac{brep} kernels with differentiable simulators~\cite{agarwal2018designvelocity}. However, for large assemblies this is computationally impractical. A second approach taken in Engineering Sketch Pad (ESP)~\cite{haimes2013esp,dannenhoffer2015sensitivity} and vCad~\cite{vcad2026exactgradients} uses a \ac{brep} kernel to construct a mesh, then differentiates w.r.t.\ the mesh. A similar approach has also been used for bidirectional editing~\cite{cascaval2022differentiable}. A third approach, and the one closest to ours, is to implement automatic differentiation at a kernel level as done by Banović \textit{et al.}~\cite{banovic2018algorithmic,banovic2024algorithmic} or, for individual NURBS surfaces with GPU acceleration rather than at a full kernel level, by \citet{prasad2022nurbsdiff}.

All three of these approaches share the benefits of \ac{brep} systems (interactively selectable faces) and their downsides: they cannot handle discrete changes in topology, \textit{e.g.}, if a face disappears after parameters are changed. More on this shortly.

\paragraph{Assembly Constraints} \ac{brep} kernels typically are accompanied by face-to-face constraint solvers~\cite{siemens2026dcubed,cadquery2026cadquery}. These do not act on the surface representations directly, but instead build analytical surrogates of the faces (\textit{e.g.}, planes and axes) and solve the assembly face mates for part poses via automatic differentiation~\cite{cadquery2026cadquery} or analytical Jacobians~\cite{westhues2026solvespace}. In our view, this approach has two limitations:

First, when a component\textquotesingle s parameters change, the solver can fail to reference the face needed for a constraint, or silently reference a different one~\cite{cascaval2023lineage}. This is the widely studied \textit{persistent naming problem}~\cite{capoyleas1996generic,kripac1997mechanism,marcheix2002survey} and means that assembly constraints, and face referencing more generally, are brittle under large parameter changes in \ac{brep}.

Second, these solvers typically only solve for the\textit{ pose }of assembly components and treat component parameters as fixed~\cite{cadquery2026cadquery,westhues2026solvespace}. Without gradients with respect to part parameters, gradient-based solvers cannot use assembly constraints to change part geometry.

\nsubsection{F-Rep Geometry Kernels}\label{sec:related-frep}

Function Representation, or \acs{frep}, models a solid as a scalar field $F$. Here, we focus on \acp{sdf} (see Section~\ref{sec:representation}).\footnote{After \ac{csg} operations such as min and max, $F$ is in general no longer the exact distance but only a bound on it~\cite{marschnerConstructiveSolidGeometry2023,hart1996}. We approach this issue by using conservative Lipschitz bounds in meshing and constraint evaluation.} \ac{frep} offers booleans which cannot fail~\cite{pasko2004function}, topology changes without special handling~\cite{osher1988fronts}, is watertight by construction~\cite{shapiro2002solid}, and represents surfaces ($F=0$) to arbitrary precision, even after Booleans~\cite{pasko2004function}.

Because of these advantages, \ac{frep} is now used commercially in engineering~\cite{ntop2026ntop63,autodesk2026fusionvolumetric,leap712024picogk,siemensNXimplicit}, but usually only as a complement to \ac{brep}, partly because it lacks explicit, referenceable edges and faces~\cite{autodesk2026fusionvolumetric,shapiro2002solid}.

\paragraph{Parallelization and Automatic Differentiation} Additionally, \ac{frep} lends itself particularly well to GPU parallelization~\cite{keeter2020massively}. This is because, in contrast to \ac{brep},  evaluating \ac{frep} geometry amounts to running the same fixed program of elementary tensor operations independently at every query point, with operations and output size that do not depend on the parameters~\cite{keeter2020massively}. For this same reason, \ac{frep} is also well-suited to automatic differentiation~\cite{fayolle2025pyfrep}.

\begin{sloppypar}
Indeed, differentiable \ac{frep} has been adopted widely, in learned shape representations~\cite{park2019deepsdf,mescheder2019occupancy}, structural topology optimization~\cite{guo2014doing,wein2020review,padhy2025treetop}, reconstruction~\cite{kania2020ucsg,yu2022capri,garifullin2026icad}, differentiable rendering~\cite{vicini2022differentiable}, and physics simulation~\cite{strecke2021diffsdfsim}.
\end{sloppypar}

Industrial \ac{frep} kernels such as nTop, PicoGK, Fusion volumetric~\cite{ntop2026ntop63,autodesk2026fusionvolumetric,leap712024picogk} do not expose gradients with respect to design parameters. But, in academic circles, there are various existing implementations of differentiable \ac{frep} that are close to our work. For example, PyFRep implements a differentiable \ac{frep} kernel but focuses mostly on field queries themselves and lacks further capabilities~\cite{fayolle2025pyfrep}, Cadjoint focuses on meshing and simulation~\cite{rehmann2026cadjoint}, and Libfive and Riso \textit{et al.} demonstrate bidirectional editing~\cite{keeter2024libfive,riso2024direct}.

\paragraph{Face Identification} As we will show later, both preserving sharp feature edges in meshing and face-to-face mates (assembly constraints) hinge on robust identification of faces. Unlike \ac{brep}, \ac{frep} does not inherently store faces explicitly~\cite{autodesk2026fusionvolumetric}. Faces can, however, be recovered from the \ac{csg} tree by tracing which leaf wins each Boolean as demonstrated in classical \ac{csg}~\cite{rossignac1989active}, \ac{brep} to implicit conversion~\cite{guo2022nhrep}, rendering of implicits~\cite{quilez2026distance}, and feature-preserving meshing~\cite{rehmann2026cadjoint}. But in all of these, face identity remains a discrete label, so face attribution cannot itself be differentiated, which is crucial especially for face-to-face assembly constraints as we will show in Section~\ref{sec:face-constraints}.

\begin{figure*}[t]
  \centering
  \input{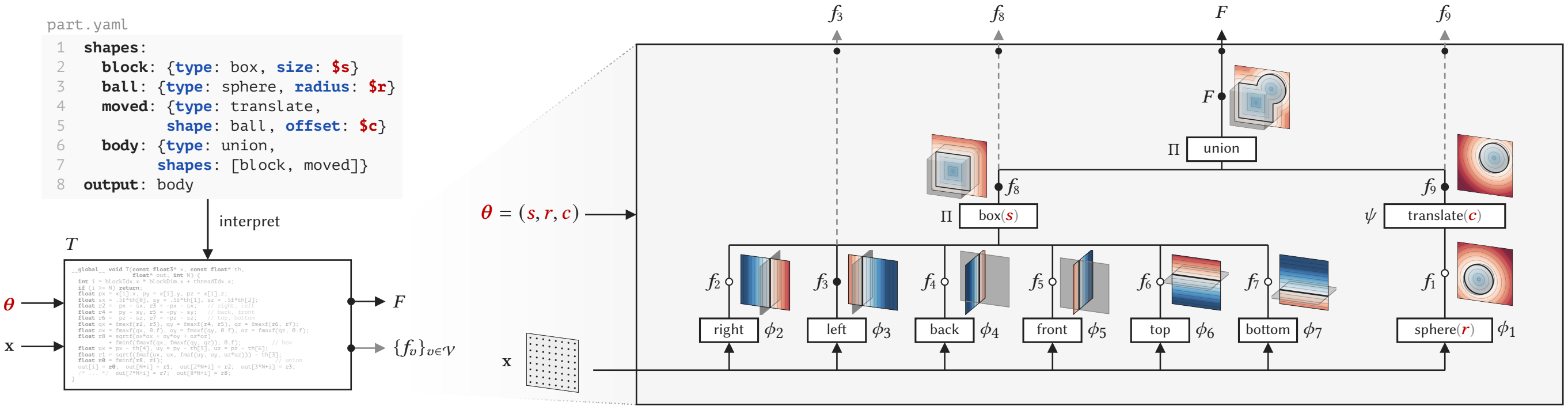}
  \caption{Geometry code (\acs{dsl} in .YAML file) is interpreted into a fixed program $T$, which maps spatial queries $\mathbf{x}$ and parameters $\boldsymbol{\theta}$ to the solid field $F$ and, depending on the application, intermediate subfields $f_v$. The program $T$ can be thought of as a \ac{csg} tree with booleans $\Pi$, transforms $\psi$, and atomic leaves $\phi_v$.}
  \label{fig:tree}
\end{figure*}

\nsubsection{Geometry-as-Code and Large Language Models}\label{sec:related-code}

Historically, CAD systems were designed for humans to create, modify, visualize, and annotate geometric representations of solid shapes~\cite{shapiro2002solid}. More recently, there has been a shift towards code-driven geometry. Large language models are now trained (via supervised fine-tuning and reinforcement learning~\cite{kolodiazhnyi2026cadrille,rukhovich2025cadrecode,guan2025cadcoder}) to write and edit CAD programs in open-source libraries such as CadQuery, build123d, USD BRep and OpenSCAD~\cite{cadquery2026cadquery,maitland2026build123d,nvidia2026usdbrep,openscad2026openscad} with at least human-level results.

In code-driven CAD, faces are no longer selected interactively by humans, but referenced by name in code. Therefore, clear, LLM-interpretable referencing of features such as faces is essential. Because of the persistent naming problem (Section~\ref{sec:related-brep}), current code-based CAD tools either do not support referencing faces~\cite{openscad2026openscad}, or reference faces through (i) geometric heuristics~\cite{cadquery2026cadquery,maitland2026build123d} (\textit{e.g.}, “the face with the largest z-coordinate”), (ii) their position in a face list that can reorder after large parameter changes~\cite{nvidia2026usdbrep}, or (iii) face IDs assigned at runtime~\cite{onshape2026associativity,siemens2026nxopen}. Section~\ref{sec:face-attribution} shows how TorchCAD references faces directly based on the structure of the \ac{csg} tree instead, with an example of how this leads to increased robustness in the case study in Section~\ref{sec:cs-simulators}.

\paragraph{Gap} There is not yet a generalized CAD kernel, whether closed- or open-source, that is both (i) differentiable and GPU-accelerated \textit{and} (ii) provides capabilities that are critical to engineering design such as persistent identification of faces, meshing and visualization that preserves sharp edges, and assembly constraints. TorchCAD v0.1 is a first step to fill this gap.

\nsection{Geometry Representation}\label{sec:representation}

\paragraph{Preliminaries} We use a \acf{sdf} representation according to~\cite{hart1996,osher2003level}. Each solid is represented by a program $T$, which maps spatial coordinates $\mathbf{x} \in \mathbb{R}^3$ and parameters $\boldsymbol{\theta} \in \mathbb{R}^p$ to the signed distance $F$ to the solid’s surface. The solid is the set $S = \{ F\le 0 \}$ with surface $\{ F = 0 \}$. The program $T$ is equivalent to a \ac{csg} tree of nodes $v$, with parameters $\boldsymbol{\theta}$ as shown in Figure \ref{fig:tree}.

In this tree, each node is either an elemental leaf field $f_v = \phi_v(\mathbf{x}, \boldsymbol{\theta})$, or recursively computes a field from its children $c \in \mathcal{C}_v$, either through a boolean $\Pi$ such as min, max, (and their smooth variants~\cite{quilez2013smooth}) and inverse:
\begin{equation*}
  f_v(\mathbf{x}, \boldsymbol{\theta}) = \Pi \big( \{ f_c(\mathbf{x}, \boldsymbol{\theta}) \}_{c \in \mathcal{C}_v} \big)
\end{equation*}
or a transform $\psi$ of its single child $c$ such as rotation or translation:
\begin{equation*}
  f_v(\mathbf{x}, \boldsymbol{\theta})  = f_c(\psi^{-1}\mathbf{x}, \boldsymbol{\theta}) .
\end{equation*}
The solid’s field $F$ is just the composite field at the root node. 

\paragraph{Atomic Primitives} We strictly distinguish between \textit{atomic primitives} (\textit{i.e.}, elemental fields, often referred to as \textit{halfspaces}~\cite{hoffmann1996roadmap,shapiro2002solid,guo2022nhrep}) and \textit{primitives} such as boxes, cylinders, or spheres, whose main function is to serve as helper functions for easier declaration in code. Primitives can consist of multiple atomic leaves $\phi_v(\mathbf{x}, \boldsymbol{\theta})$. For example, a cylinder is assembled through an intersection of flat end caps and an axisymmetric mantle, so it consists of three atomics.\footnote{Note: there are some cases where the atomic and the primitive are equivalent, \textit{e.g.}, a sphere or Bézier surface.} Only atomic primitives can act as leaves $\phi_v(\mathbf{x}, \boldsymbol{\theta})$ of our tree. We label atomics in three categories: flat, axisymmetric, and “freeform”, which will be needed for measuring face-to-face constraints as described in Section~\ref{sec:face-constraints}.

\paragraph{Kernel} In our implementation, a \ac{dsl} in YAML files as shown in Figure~\ref{fig:tree} is interpreted into an executable program $T$ which is CUDA-compiled or executed eagerly in PyTorch. Crucially, \textit{the program }$T$\textit{ does not only return the solid field }$F$\textit{ but also the subfields at any set of nodes }$\mathcal{V}$\textit{ in the \ac{csg} tree:}
\begin{equation*}
  (\mathbf{x}, \boldsymbol{\theta}) \; \overset{T}{\longmapsto} \; F, \; \; \; \{ f_v \}_{v \in \mathcal{V}}
\end{equation*}
Via automatic differentiation, gradients can be obtained both with respect to $\mathbf{x}$ and $\boldsymbol{\theta}$:\begin{equation*}
  \nabla_{\mathbf{x}} F, \quad
  \{ \nabla_{\mathbf{x}} f_v \}_{v \in \mathcal{V}}
\end{equation*}
\begin{equation*}
  \frac{\partial F}{\partial \boldsymbol{\theta}}, \quad
  \Big\{ \frac{\partial f_v}{\partial \boldsymbol{\theta}} \Big\}_{v \in \mathcal{V}} .
\end{equation*}
Automatic differentiation also allows for higher-order gradients in both $\mathbf{x}$ and $\boldsymbol{\theta}$.

\paragraph{Batching} In our implementation, the program $T$ can be called using large batches of queries $\Theta = \{\boldsymbol{\theta}_1,\dots,\boldsymbol{\theta}_B\} \in \mathbb{R}^{B\times p}$ and $X = \{\mathbf{x}_1,\dots,\mathbf{x}_N\} \in \mathbb{R}^{N
  \times 3}$:
\begin{equation*}
  (X, \Theta) \overset{T}{\longmapsto} F, \; \{ f_v \}_{v \in \mathcal{V}} \in \mathbb{R}^{B \times N} .
\end{equation*}
Batched processing allows us to perform GPU-parallelized computation (\textit{e.g.}, of constraint residuals) for many designs $\boldsymbol{\theta}$ simultaneously.

\nsubsection{Geometry Definition and Editing via DSL}\label{sec:dsl}

In the YAML-based \ac{dsl}, a program declares parameters and shapes where each shape is either a primitive or an operation on other shapes:

\par\vspace{\codeabove}\noindent\begin{lrbox}{\tcodesnip}\begin{minipage}[t]{\columnwidth}
\codefile{\hspace*{15.65pt}bracket.yaml}
\begin{lstlisting}[style=tcad, language=tcadyaml, morekeywords={[1]plane,axis,min,max,offset,control_points,curve,density},alsoletter={.}, morekeywords={[2]import,curves,bracket,bracket.bracket,plate,boss_circle,boss,cap,cap.cap,arch,dome,block,b_slides},moreemph={boss_r,\$boss_r}, xleftmargin=25.65pt, linewidth=\dimexpr\columnwidth-15.65pt\relax]
params: {boss_r: 0.5}
shapes:
  plate: {type: box,
          size: [2.4, 1.6, 0.4]}
  boss_circle: {type: circle, radius: $boss_r,
                center: [0.35, 0], plane: xy}
  boss: {type: extrude, shape: boss_circle,
         axis: z, min: -0.2, max: 0.6}
  bracket: {type: union, shapes: [plate, boss]}
output: bracket
\end{lstlisting}
\end{minipage}\end{lrbox}%
\usebox{\tcodesnip}\llap{\raisebox{\dimexpr\ht\tcodesnip-\height+0.5pt\relax}{\def\bracketart{figures/bracket_render}\input{figures/bracket_render.tex}}}\par\medskip

Parameters $\boldsymbol{\theta}$ such as \tcode{boss_r} are referenced with \tcode{\$} and can later be overridden with PyTorch tensors. Programs can import other programs as components in assemblies:

\par\vspace{\codeabove}\noindent\begin{minipage}{\columnwidth}
\codefile{assembly.yaml}
\begin{lstlisting}[style=tcad, columns=flexible, language=tcadyaml, morekeywords={[1]plane,axis,min,max,offset,control_points,curve,density},alsoletter={.}, morekeywords={[2]import,curves,bracket,bracket.bracket,plate,boss_circle,boss,cap,cap.cap,arch,dome,block,b_slides},moreemph={boss_r,\$boss_r}]
import: {bracket: bracket.yaml, cap: cap.yaml}
\end{lstlisting}
\end{minipage}\par\medskip

\noindent Then, for usage in Python (\textit{e.g.}, in optimization or training), the program is loaded once:

\par\vspace{\codeabove}\noindent\begin{minipage}{\columnwidth}
\codefile{optimization.py}
\begin{lstlisting}[style=tcad, language=tcadpy, morekeywords={[1]mass_properties,compute_volume,compute_surface_area,visualize}]
prog = CADProgram.load_from_yaml('assembly.yaml')
\end{lstlisting}
\end{minipage}\par\medskip

\noindent and can then be evaluated (\textit{i.e.}, call $F(\mathbf{x}, \boldsymbol{\theta})$) for a batch of $B$ parameter values \tcode{b_z} at query points $\mathbf{x}$, which evaluates $B$ different geometries in \textit{parallel} in a single call:

\par\vspace{\codeabove}\noindent\begin{minipage}{\columnwidth}
\codefile{optimization.py}
\begin{lstlisting}[style=tcad, language=tcadpy, morekeywords={[1]mass_properties,compute_volume,compute_surface_area,visualize}]
F = prog.with_params(b_z=b_z)(x)  # F['a']: [B, N]
\end{lstlisting}
\end{minipage}\par\medskip

\noindent Batching applies to the functionalities that follow below as well. For example, solid-solid interference and face mates can be checked on hundreds of geometries simultaneously on GPU provided enough memory  is available.

\paragraph{DSL Syntax} In our view, the specifics of the syntax are secondary. We find that LLMs generalize to our syntax given some basic documentation without specific tailoring. Figure~\ref{fig:teaser} shows the breadth of geometries that can be created this way.

\nsubsection{Face Attribution}\label{sec:face-attribution}

We now introduce a continuous metric to attribute a given point $\mathbf{x}$ on the solid face $\{F=0\}$ to atomic leaves of the tree. This paves the way for face-to-face constraints (Section~\ref{sec:face-constraints}) and sharp-meshing with face and edge labeling (Section~\ref{sec:meshing}).

Sharp boolean operations such as $\max(f_c, f_{c'})$ or $\min(f_c, f_{c'})$ do not actually modify the child’s field values. Instead, these merely \textit{select }which child is “passed on” to the next node towards the root of the \ac{csg} tree. Consequently, if only sharp boolean operations are used, $F(\mathbf{x})$ is locally the field of \textit{one leaf }that has been passed through a chain of transforms $\Psi_v = \psi_1 \circ \psi_2 \circ \dots$. This leaf has “won” each min or max operation between leaf and root. We call this the \textit{active leaf} $v^*$:\footnote{If $\Pi_\text{Inverse} : f_v = -f_c$ or $\Pi_\text{Subtract} : f_v = \max(f_c, -f_{c'})$ are used, this can also be negative: $F(\mathbf{x}, \boldsymbol{\theta}) = \, -\phi_{v^*}(\Psi_{v^*}^{-1}\mathbf{x}, \boldsymbol{\theta})$.}
\begin{equation*}
  v^*(\mathbf{x}) \;:\; F(\mathbf{x}, \boldsymbol{\theta}) = \phi_{v^*}(\Psi_{v^*}^{-1}\mathbf{x}, \boldsymbol{\theta})
\end{equation*}
\noindent As discussed in Section~\ref{sec:related-frep}, attributing faces to leaves is not new. Unlike prior work, however, we introduce \textit{a continuous metric} which provides a differentiable measure by how much the active leaf “wins” at any spatial query $\mathbf{x}$. We call this the \text{winning margin. }

\paragraph{Winning Margin} For a leaf $v$, we trace the booleans $\Pi$ on its path from leaf to root. The winning margin $m_v(\mathbf{x}, \boldsymbol{\theta})$ measures, for a given $\mathbf{x}$, \textit{the smallest amount by which the leaf wins all booleans on this path. }It is positive where $v$ is the active leaf and negative otherwise.
\begin{equation}\label{eq:margin}
  m_v(\mathbf{x}, \boldsymbol{\theta}) = \min_{\Pi \text{ on the path of } v} \;  \Big[ \operatorname{sgn}(\Pi) \big( f_{c'}(\mathbf{x}, \boldsymbol{\theta}) -
  f_c(\mathbf{x}, \boldsymbol{\theta}) \big)  \Big]
\end{equation}
where $c$ is the child of $\Pi$ on the path of $v$, $c'$ is its sibling,\footnote{In a difference, the subtracted sibling enters as $-f_{c'}$. For booleans with >2 inputs (\textit{e.g.}, union of three bodies), $\Pi$ first combines all other children into one sibling $f_{c'}$.} and $\operatorname{sgn}(\Pi)$ is $+1$ for min (union) and $-1$ for max (intersection, difference).

\paragraph{Face and Edge Attribution} Generally, a \textit{face can be attributed to an atomic leaf }when the transformed leaf’s signed distance field is zero, and when its winning margin is positive:
\begin{equation*}
  \begin{aligned}
  \Gamma_v = \{\, \mathbf{x} :\; & \phi_v(\Psi_v^{-1}\mathbf{x}, \boldsymbol{\theta}) = 0, \\
  & m_v(\mathbf{x}, \boldsymbol{\theta}) \ge 0 \,\}
  \end{aligned}
\end{equation*}
\paragraph{Edges} Since an edge is where two faces meet, an edge is where atomic leaves’ transformed \acp{sdf} are zero, and where both their winning margins are zero:
\begin{equation*}
  \begin{aligned}
  E_{vw} = \{\, \mathbf{x} :\; & \phi_v(\Psi_v^{-1}\mathbf{x}, \boldsymbol{\theta}) = \phi_w(\Psi_w^{-1}\mathbf{x}, \boldsymbol{\theta}) = 0, \\
  & m_v(\mathbf{x}, \boldsymbol{\theta}) = m_w(\mathbf{x}, \boldsymbol{\theta}) = 0 \,\}
  \end{aligned}
\end{equation*}
Likewise, a corner is a point where three leaves are zero and all their winning margins are zero.

\begin{figure}[H]%
  \centering
  \input{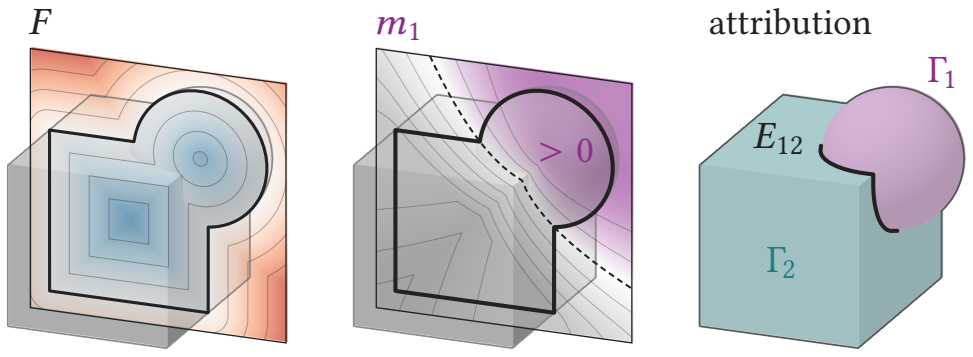}
  \caption{Union of $f_1$ (sphere) and $f_2$ (box). Left: $F(\mathbf{x}) = \min(f_1, f_2)$. Center: Winning margin $m_1(\mathbf{x})$. Right: Faces and edges on $\{F=0\}$ attributed via margins: $\Gamma_1$ where $m_1 > 0$, $E_{12}$ where $m_1 = m_2 = 0$.}
  \label{fig:margin}
\end{figure}

\paragraph{Example} For a single union $F = \min(f_1, f_2)$, the winning margin of leaf 1 is:
\begin{equation*}
  m_1(\mathbf{x}, \boldsymbol{\theta}) = f_2(\mathbf{x}, \boldsymbol{\theta}) - f_1(\mathbf{x}, \boldsymbol{\theta}) ,
\end{equation*}
so that the solid’s surface $\{ F(\mathbf{x}) = 0 \}$ is identical to $\{ f_1(\mathbf{x}) = 0\}$ for all $\mathbf{x}$ where $m_1(\mathbf{x}) \ge 0$ as shown in Figure~\ref{fig:margin}.\footnote{In the figure, we neglect that $f_2$ (box) itself consists of a boolean over atomics (halfspaces, one for each face), and we don’t show the edges between these faces.}

\paragraph{Special Case: Smooth Booleans.} Smooth booleans can be useful, especially the cubic SMin~\cite{quilez2013smooth} which approximates an edge fillet. At a blend $\Pi_\text{SMin}$ with radius $r_\Pi$, we add the term $-r_\Pi$ to Equation~\eqref{eq:margin} when SMin is encountered:
\begin{equation}\label{eq:margin-smooth}
  m_v(\mathbf{x}, \boldsymbol{\theta}) = \min_{\Pi \text{ on the path of } v} \Big[ \operatorname{sgn}(\Pi) \big( f_{c'}(\mathbf{x}, \boldsymbol{\theta}) - f_c(\mathbf{x}, \boldsymbol{\theta}) \big) - r_\Pi \Big]
\end{equation}
And, since the blend region constitutes its own face, we can also trace its own margin:
\begin{equation*}
  m_{\text{blend}}(\mathbf{x}, \boldsymbol{\theta}) = r_\Pi - \lvert f_c(\mathbf{x}, \boldsymbol{\theta}) - f_{c'}(\mathbf{x}, \boldsymbol{\theta}) \rvert
\end{equation*}

\begin{figure}[!ht]
  \centering
  \input{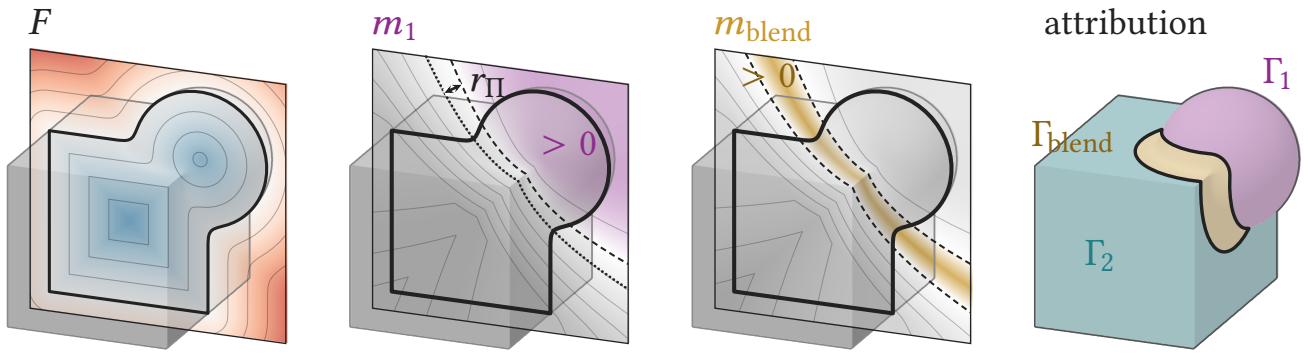}
  \caption{Smooth union of radius $r_\Pi$. The zero line of $m_1$ moves by $r_\Pi$ from the sharp switch line $f_1 = f_2$ (dotted). $\Gamma_\text{blend}$ is the set $\{m_\text{blend} > 0, F = 0\}$.}
  \label{fig:blend}
\end{figure}

\paragraph{Implementation} In practice, we do not walk the tree any time we want to identify a face. Instead, since $T$ can return any intermediate subfields besides $F$, we set it up to return all fields that Equation~\eqref{eq:margin} needs, in the same forward pass and at about the cost of computing $F$ only. We then compute the margin according to Equations~\eqref{eq:margin} and~\eqref{eq:margin-smooth} in parallel, since the order of operations in the minimum over $\Pi$ does not matter. Of course, the winning margin $m_v$ is differentiable w.r.t. $\mathbf{x}$ and $\boldsymbol{\theta}$ via automatic differentiation.

\nsection{Face-to-Face Constraint Residuals}\label{sec:face-constraints}

TorchCAD builds face-to-face constraints directly on the face attribution discussed in Section~\ref{sec:representation}. Constraints such as touch, distance or angle are declared in the YAML \ac{dsl} and evaluated jointly with a single call: \tcode{prog.evaluate_constraints()}. This call does \textit{not solve }these constraints. Instead, it returns two \textit{differentiable} quantities for each constraint. The residual $R_{vw}$ measures the relation between the two faces (\textit{e.g.}, their distance or the angle between their normals). The exposure $M_{vw}$ is the lesser of the two faces\textquotesingle{} best winning margins. Both are evaluated on point sets $\mathcal{X}_v$ and $\mathcal{X}_w$ of the leaves:
\begin{align*}
  R_{vw} &= R(\mathcal{X}_v, \mathcal{X}_w, \boldsymbol{\theta}) \\
  M_{vw} &= \min_{u \in \{v,w\}} \, \max_{\mathbf{x} \in \mathcal{X}_u} m_u(\mathbf{x}, \boldsymbol{\theta})
\end{align*}
$M_{vw}$ is always used as an inequality $M_{vw} \ge 0$. Intuitively, this expresses that the referenced face should exist where the constraint is measured. $M_{vw} < 0$ measures by how much a referenced face is buried under competing atomic leaves. Since $M_{vw}$ is continuous and differentiable, assembly constraints can natively handle referencing of faces which are currently not on the solid's surface. How the point sets $\mathcal{X}_v$ and $\mathcal{X}_w$ are found depends on the type of constraint, which we discuss in Section~\ref{sec:point-sets}.

The system of residuals of all face-to-face constraints can then be solved (\textit{e.g.}, with a Newton-type solver), used directly in training losses, or used as a differentiable acceptance criterion in tolerance stack-ups (as in the case study in Section~\ref{sec:cs-tolerancing}).

\nsubsection{Point Sets and Inner Search}\label{sec:point-sets}

We distinguish two categories of constraints by how we find the point sets $\mathcal{X}_v$ and $\mathcal{X}_w$.

\begin{figure}[!ht]
  \centering
  \input{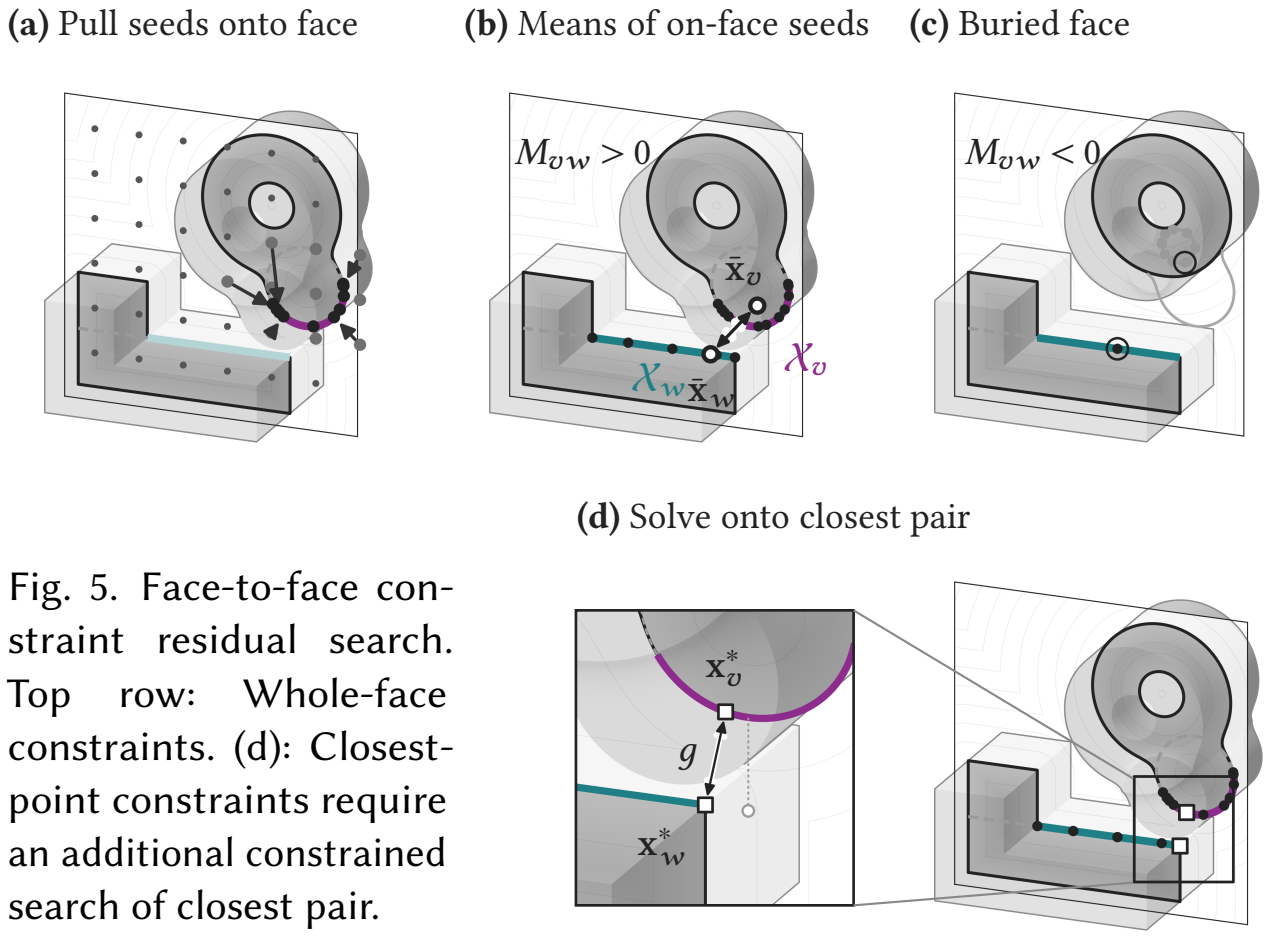}%
  \llap{\raisebox{6pt}{\begin{minipage}[b]{0.34\columnwidth}\raggedright
    \captionsetup{type=figure}
    \caption{Face-to-face constraint residual search. Top row: Whole-face constraints. (d): Closest-point constraints require an additional constrained search of closest pair.}
    \label{fig:faces}
  \end{minipage}}\hspace{0.66\columnwidth}}
\end{figure}

\paragraph{Whole-Face Constraints} In this category, the relation between faces is independent of the location of the measurement. For example, parallelism of two flat faces or the angle between two cylinders’ axes can be measured anywhere on the faces. For these constraints, $\mathcal{X}_v$ (and $\mathcal{X}_w$, respectively) are found by starting from a grid of points near face $v$ and pulling each seed onto its exposed part of the face (towards higher margin) as shown in Figure~\ref{fig:faces}a). We then evaluate $R_{vw}$ at the mean $\bar{\mathbf{x}}_v$ (Figure~\ref{fig:faces}b), and $M_{vw}$ on the whole face. If an atomic leaf is “buried” so that no seed can reach an exposed part, then $M_{vw} < 0$ as shown in Figure~\ref{fig:faces}c).

\paragraph{Closest-Point Constraints} For this type of constraints, the relation of interest depends on where it is measured. For example, the minimum distance between a curved and a flat face is sensitive to measurement location. Here, each point set consists of a single point, $\mathcal{X}_{v/w} = \{ \mathbf{x}_{v/w}^* \}$, which we find with a constrained inner search that starts from the on-face seeds (Figure~\ref{fig:faces}d). In practice, the closest-point constraints shown in Table~\ref{tab:constraints} all require finding the closest pair, so for all of these we minimize $1/2 \lVert\mathbf{x}_v - \mathbf{x}_w\rVert$ subject to $\phi_v(\mathbf{x}_v) = \phi_w(\mathbf{x}_w) = 0$ and $ m_v(\mathbf{x}_v) \geq 0,  m_w(\mathbf{x}_w) \geq 0$. We use \ac{sqp} for this inner optimization. Then, once $\mathbf{x}_v^*$ and $\mathbf{x}_w^*$ are found, we return $R_{vw}$ and $M_{vw}$ at $\mathbf{x}_v^{*}, \mathbf{x}_w^{*}$.

\subsection{Overview of Implemented Face-to-Face Constraints}\label{sec:constraint-overview}

\begin{table}[t]
  \caption{Face-to-face constraints in TorchCAD between flat~(\fF), axial~(\fA) and freeform~(\fS) faces, with the number of equality\,/\,inequality components of $R_{vw}$. Each constraint adds the exposure inequality $M_{vw} \geq 0$: \textit{somewhere} on each face for whole-face constraints, and \textit{at} the closest pair for closest-point constraints~($\star$).}
  \label{tab:constraints}
  \newcommand{\fc}[1]{{\fontsize{9}{9}\selectfont #1}}
  \fontsize{8}{9.6}\selectfont
  \renewcommand{\arraystretch}{1.12}
  \setlength{\tabcolsep}{3pt}
  \begin{tabular*}{\columnwidth}{@{\extracolsep{\fill}}l l c @{\hspace{7pt}}|@{\hspace{7pt}} l l c@{}}
  \toprule
  Constraint & Faces & Eq.\,/\,Ineq. & Constraint & Faces & Eq.\,/\,Ineq. \\
  \midrule
  Touch         & \fc{\fF}       & 3\,/\,--    & Distance           & \fc{\fF\,\fA}                   & 2--3\,/\,-- \\
  Align         & \fc{\fF}       & 3\,/\,--    & Gap                & \fc{\fF}                        & 2\,/\,1--2 \\
  Parallel      & \fc{\fF\,\fA}  & 1--2\,/\,-- & Seat (3-2-1)       & 3$\times$\fc{\fF}               & 6\,/\,-- \\
  Perpendicular & \fc{\fF\,\fA}  & 1--2\,/\,-- & Distance$^{\star}$ & \fc{\fF\,\fA\,\fS}              & 1\,/\,-- \\
  Angle         & \fc{\fF\,\fA}  & 1\,/\,--    & Tangent$^{\star}$  & \fc{\fF\,\fA\,\fS}$^{\dagger}$  & 2--3\,/\,0--1 \\
  Coaxial       & \fc{\fA}       & 4\,/\,--    & Gap$^{\star}$      & \fc{\fF\,\fA\,\fS}$^{\dagger}$  & --\,/\,1 \\
  \bottomrule
  \end{tabular*}
  \par\vspace{2pt}\raggedright{\fontsize{7}{8.4}\selectfont $^{\dagger}$\,Not both faces flat.\par}
\end{table}

Once the point sets $\mathcal{X}_{v/w}^*$ are found, we measure the quantity of interest, typically a distance or angle or both. Table~\ref{tab:constraints} shows an overview of the face-to-face constraints currently implemented in TorchCAD.

\paragraph{Normal and Axis}  To measure angles on flat and curved faces, we use face normals directly from the leaf’s transformed field:
\begin{equation*}
  \mathbf{n}_v = \frac{\nabla \phi_v (\Psi_v^{-1} \mathbf{x})}{\left\| \nabla \phi_v (\Psi_v^{-1} \mathbf{x}) \right\|}
\end{equation*}
For the cases where angles or distances between axes are needed, which is typical for axisymmetric faces, we also carry an “axis” datum $\mathbf{a}_v$, which is also mapped to world coordinates via $\Psi_v$ to evaluate constraints. 

\paragraph{Gradients} We implicitly differentiate $R_{vw}$ and $M_{vw}$ at the found sets $\mathcal{X}_{v/w}^*$ and never backpropagate through the inner search for the sets themselves:
\begin{equation*}
  \frac{\mathrm{d} R_{vw}}{\mathrm{d} \boldsymbol{\theta}}\bigg|_{\mathcal{X}_v^*, \mathcal{X}_w^*}, \quad \frac{\mathrm{d} M_{vw}}{\mathrm{d} \boldsymbol{\theta}}\bigg|_{\mathcal{X}_v^*,
  \mathcal{X}_w^*}
\end{equation*}
Having gradients allows us to then \textit{solve} $R_{vw}$ and $M_{vw}$ using Newton-style projection or gradient descent. The outcome is very similar to typical \ac{brep} CAD systems with assembly constraint solvers, except that the solve takes place \textit{directly on the \ac{frep} geometry representation} (with the exception of the axis datum). 

\subsection{Robust Referencing}\label{sec:naming}

A touch constraint between two components can be declared as:

\par\vspace{\codeabove}\noindent\begin{minipage}{\columnwidth}
\codefile{mate.yaml}
\begin{lstlisting}[style=tcad, language=tcadyaml, morekeywords={[1]plane,axis,min,max,offset,control_points,curve,density},alsoletter={.}, morekeywords={[2]import,curves,bracket,bracket.bracket,plate,boss_circle,boss,cap,cap.cap,arch,dome,block,b_slides},moreemph={boss_r,\$boss_r}]
constraints:
  b_on_a: {type: touch,
           face_a: plate/top, face_b: block/bottom}
\end{lstlisting}
\end{minipage}\par\medskip

\noindent Each face is referenced by a path \tcode{shape/face}, where primitives and operations name faces by default (\textit{e.g.}, \tcode{top} and \tcode{bottom} for a box, or \tcode{start} and \tcode{end} for an extrude). Then, face-to-face constraints can be evaluated for a batch of geometries:

\par\nopagebreak\vspace{\codeabove}\noindent\begin{minipage}{\columnwidth}
\codefile{optimization.py}
\begin{lstlisting}[style=tcad, language=tcadpy, morekeywords={[1]mass_properties,compute_volume,compute_surface_area,visualize}]
R = prog.with_params(b_z=b_z).evaluate_constraints()
\end{lstlisting}
\end{minipage}\par\medskip

\noindent Unlike constraints in \ac{brep} kernels, these residuals are well-defined even when a referenced face is buried or absent, because each face is named and referenced by its leaf in the \ac{csg} tree. Thus, $R_{vw}$ and $M_{vw}$ are well-defined for all $\boldsymbol{\theta}$, independent of topological state, \textit{i.e.}, faces can also be referenced if they don’t currently “exist”. Changes in topology are therefore no inherent issue in TorchCAD, except that they might be associated with discontinuous gradients.

\nsection{Meshing}\label{sec:meshing}

\begin{figure*}[t]
  \centering
  \input{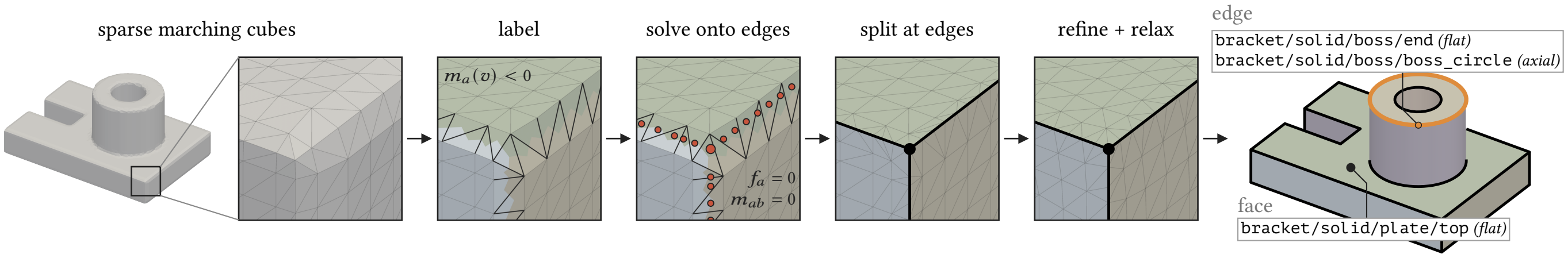}
  \caption{Overview of Feature Meshing. A \acs{dmc} base mesh is labelled by face descent. Then, edge midpoints of ambiguous elements are split and solved onto edges and corners, and the mesh is rebuilt locally. The final feature mesh's labeled edges and faces derive their names directly from geometry code.}
  \label{fig:meshing}
\end{figure*}

One important function of CAD is to pass on meshes to simulators, \textit{e.g.}, for physics simulation. And, even though direct rendering is common with \acp{sdf}~\cite{hart1996,keeter2020massively,keeter2026fidget}, in TorchCAD we visualize solids by rendering meshes using PyVista~\cite{sullivan2019pyvista}. In mesh extraction, we are typically looking to find the zero-level set $F = 0$ as a surface mesh $\mathcal{M}$ of points $\mathbf{p}_i$ (also referred to as \textit{nodes} or \textit{vertices}). Typically, this is done using marching cubes~\cite{lorensen1987marching} or \ac{dmc}~\cite{nielson2004dualmarching}. \ac{dc}~\cite{ju2002dual} and extended marching cubes~\cite{kobbelt2001feature} also use the field normals $\nabla F$ and a small linearized solve to place vertices on sharp edges. More recent meshing algorithms leverage automatic differentiability to allow gradient-based optimization of the underlying field $F$~\cite{remelli2020meshsdf,shen2021dmtet,shen2023flexicubes,binninger2025tetweave}.

However, all these only operate on a monolithic field $F$, since this is typically assumed to be all that is available. As a result, $\mathcal{M}$ is always a monolithic surface, \textit{i.e.}, there are no selectable faces and edges as there would be in \ac{brep} CAD tools. In contrast, TorchCAD also exposes the leaf fields $\phi_v(\mathbf{x}, \boldsymbol{\theta})$ and their margins $m_v(\mathbf{x}, \boldsymbol{\theta})$ as described in Section~\ref{sec:face-attribution}. We can use this comparatively rich information for two purposes:

(i) \textit{Labeled faces and edges:} Each mesh point $\mathbf{p}_i$ is assigned to the leaf $v$ whose margin is positive. Points on edges are assigned to two leaves, and points on corners to three.

(ii) \textit{Well-conditioned sharp edge search:} Locating a sharp edge in only $F$ requires finding a crease in the composite field. \acl{dc} tackles this by approximating the location of this crease from surface normals. However, with the leaf fields and margins available, an edge can instead be found as the intersection of two smooth faces. This makes for a well-conditioned search. Similar ideas have previously been leveraged in \ac{brep} \ac{csg} by \citet{requicha1985boolean} and in implicit surface networks~\cite{du2022robust,ju2024adaptive}.

In practice, we first extract an initial base mesh with \ac{dmc}. Then, labeling and edge finding act on this base mesh. Figure~\ref{fig:meshing} provides a rough overview.

\paragraph{Marching Cubes with Octree} We extract the initial mesh with dual marching cubes~\cite{nielson2004dualmarching}, but dual contouring~\cite{ju2002dual} itself is not used at this stage. \ac{dc} is not needed since the edges are found in a later step. To avoid the cubic cost of a dense grid at fine resolution, we use an octree similar to the one in solid-to-solid interference checking (see Section~\ref{sec:interference}). Here, the octree splits a cell $C$ with center $\mathbf{x}_C$ and half-diagonal $r_C$ only if it can contain the surface:
\begin{equation*}
  \lvert F(\mathbf{x}_C) \rvert \leq L \cdot r_C
\end{equation*}
\noindent where we use $L = 1.1$ by default and raise $L$ automatically on fields that are not eikonal. This meshing algorithm is also available as a standalone function in TorchCAD as \tcode{prog.mesh(surface='dmc')} and returns a surface mesh.\footnote{Similarly, \tcode{prog.volume_mesh()} returns a tetrahedral mesh for finite element analysis using isosurface stuffing~\cite{labelle2007isosurface}.} This mesh has no face or edge labels, and beveled edges as shown in Figure~\ref{fig:meshing}.

\subsection{Feature Meshing}
Given a \ac{dmc} base mesh, we first use 1--3 Newton steps to refine each point $\mathbf{p}_i$ onto the surface $F = 0$.

\paragraph{Label} We then assign each point $\mathbf{p}_i$ the leaf $v$ whose margin is positive, \textit{i.e.}, $m_v(\mathbf{p}_i) > 0$, and write $\mathbf{p}_v$ for a point assigned to leaf $v$. This is equivalent to face ownership as described in Section~\ref{sec:face-attribution}.

\paragraph{Solve onto Edges} As illustrated in Figure~\ref{fig:meshing}, some mesh elements cannot be attributed unambiguously to a single leaf because their three vertices $\mathbf{p}_i$ do not all belong to the same leaf. For such an element, we search for two \textit{new} points $\mathbf{p}_{vw}$ starting on the midpoints of both ambiguous mesh edges and project them onto the solid's edge by solving this system:\footnote{This system implicitly also solves for $\phi_w(\Psi_w^{-1}\mathbf{p}) = 0$ since this falls automatically out of $\phi_v(\Psi_v^{-1}\mathbf{p}) = 0$ when $m_v(\mathbf{p}) = m_w(\mathbf{p})$ is satisfied. Including all three equations would result in a redundant system. We choose to include $m_v(\mathbf{p}) - m_w(\mathbf{p}) = 0$ instead of a second leaf term because it can be used natively with blends (smooth union).}
\begin{equation}
      \text{find} \quad \mathbf{p}_{vw} \quad \text{s.t.:} \quad
  \begin{pmatrix}
    \phi_v(\Psi_v^{-1}\mathbf{p}_{vw}) \\
    m_v(\mathbf{p}_{vw}) - m_w(\mathbf{p}_{vw})
  \end{pmatrix} = \mathbf{0}
  \label{eq:find1}
\end{equation}

In the special case of a corner element, all three vertices are attributed to a different leaf. In this case, we split the mesh edges and solve for $\mathbf{p}_{uv}$, $\mathbf{p}_{vw}$, and $\mathbf{p}_{uw}$ normally using Equation~\eqref{eq:find1}, but we additionally solve for the corner itself, starting at the center of the element, by adding one additional margin row for leaf $u$:
\begin{equation}
      \text{find} \quad \mathbf{p}_{uvw} \quad \text{s.t.:} \quad
  \begin{pmatrix}
    \phi_u(\Psi_u^{-1}\mathbf{p}_{uvw}) \\
    m_u(\mathbf{p}_{uvw}) - m_v(\mathbf{p}_{uvw}) \\
    m_u(\mathbf{p}_{uvw}) - m_w(\mathbf{p}_{uvw})
  \end{pmatrix} = \mathbf{0}
    \label{eq:find2}
\end{equation}
All these systems are solved in parallel using Gauss--Newton projection with a minimum-norm step, which is possible because the winning margin is continuous and differentiable in $\mathbf{x}$. The points (shown in red in Figure~\ref{fig:meshing}) then lie exactly on the edges $E_{vw}$, or on corners.

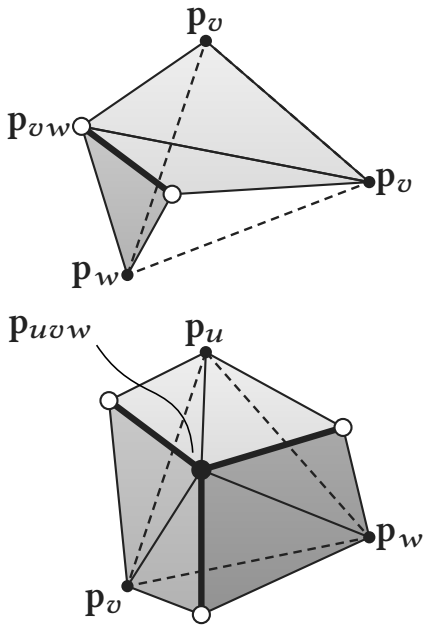
\begin{wrapfigure}{r}{\dimexpr 0.38\columnwidth-12pt\relax}
  \vspace{-6pt}%
  \makebox[\linewidth][r]{\begin{minipage}{0.38\columnwidth}
    \centering
    \begin{tikzpicture}[
    x={(0.6cm,-0.45cm)}, y={(-1.0cm,-0.3cm)}, z={(0cm,1cm)}, scale=1.45,
    newtri/.style={draw=meshink, line width=0.4pt, line join=round},
    oldtri/.style={draw=meshink, line width=0.45pt, dash pattern=on 1.6pt off 1.1pt, line join=round},
    edgecurve/.style={draw=meshink, line width=1.2pt, line cap=round, line join=round},
    vtx/.style={circle, fill=meshink, inner sep=0pt, minimum size=2.3pt},
    sol/.style={circle, fill=white, draw=meshink, line width=0.4pt, inner sep=0pt, minimum size=3.2pt},
    corner/.style={circle, fill=meshink, inner sep=0pt, minimum size=3.8pt},
    lab/.style={inner sep=1pt, text=meshink, font=\fontsize{7}{8}\selectfont},
  ]
  \definecolor{meshink}{HTML}{222222}
  \definecolor{meshline}{HTML}{4A4A4A}
  \definecolor{topA}{HTML}{EFEFEF}\definecolor{topB}{HTML}{DCDCDC}
  \definecolor{lefA}{HTML}{C9C9C9}\definecolor{lefB}{HTML}{B2B2B2}
  \definecolor{rigA}{HTML}{A9A9A9}\definecolor{rigB}{HTML}{929292}

  \begin{scope}[shift={(-0.15cm,0.1cm)}]
    \coordinate (j) at (-0.676,-0.776,0);%
    \coordinate (k) at (0.701,-0.695,0);%
    \coordinate (i) at (0.021,0,-0.521);%
    \coordinate (ij) at (-0.3275,0,0);
    \coordinate (ki) at (0.3608,0,0);
    \shade[top color=lefA, bottom color=lefB] (i) -- (ij) -- (ki) -- cycle;
    \shade[top color=topA, bottom color=topB] (ij) -- (j) -- (k) -- (ki) -- cycle;
    \draw[newtri] (i) -- (ij) -- (ki) -- cycle;
    \draw[newtri] (ij) -- (j) -- (k) -- cycle;
    \draw[newtri] (ij) -- (k) -- (ki);
    \draw[oldtri] (i) -- (j) -- (k) -- cycle;
    \draw[edgecurve] (ij) -- (ki);
    \node[vtx] at (i) {};
    \node[vtx] at (j) {};
    \node[vtx] at (k) {};
    \node[sol] at (ij) {};
    \node[sol] at (ki) {};
    \node[lab, above] at (j) {$\mathbf{p}_v$};
    \node[lab, right] at (k) {$\mathbf{p}_v$};
    \node[lab, left] at (i) {$\mathbf{p}_w$};
    \node[lab, left, inner sep=1.5pt] at (ij) {$\mathbf{p}_{vw}$};
  \end{scope}

  \begin{scope}[shift={(0.35cm,-1.42cm)}]%
    \begin{scope}[shift={(-0.15cm,0.1cm)}]
      \coordinate (i) at (-0.843,-0.526,0);%
      \coordinate (j) at (-0.562,0,-0.783);%
      \coordinate (k) at (0,-0.766,-0.537);%
      \coordinate (ij) at (-0.7025,0,0);
      \coordinate (jk) at (0,0,-0.66);
      \coordinate (ki) at (0,-0.646,0);
      \coordinate (c) at (0,0,0);
      \shade[top color=topA, bottom color=topB] (i) -- (ij) -- (c) -- (ki) -- cycle;
      \shade[top color=lefA, bottom color=lefB] (ij) -- (j) -- (jk) -- (c) -- cycle;
      \shade[top color=rigA, bottom color=rigB] (jk) -- (k) -- (ki) -- (c) -- cycle;
      \draw[newtri] (i) -- (ij) -- (j) -- (jk) -- (k) -- (ki) -- cycle;
      \draw[newtri] (i) -- (c) (j) -- (c) (k) -- (c);
      \draw[oldtri] (i) -- (j) -- (k) -- cycle;
      \draw[edgecurve] (ij) -- (c) -- (ki) (jk) -- (c);
      \node[vtx] at (i) {};
      \node[vtx] at (j) {};
      \node[vtx] at (k) {};
      \node[sol] at (ij) {};
      \node[sol] at (jk) {};
      \node[sol] at (ki) {};
      \node[corner] at (c) {};
      \node[lab, above] at (i) {$\mathbf{p}_u$};
      \node[lab, below left, inner sep=0.5pt] at (j) {$\mathbf{p}_v$};
      \node[lab, right] at (k) {$\mathbf{p}_w$};
      \def\leader{($(c)+(-1.12pt,2.24pt)$) .. controls ($(c)+(-1.4pt,6.6pt)$) and ($(c)+(-3.2pt,8.6pt)$) .. ($(c)+(-6.5pt,10.2pt)$) .. controls ($(c)+(-9.6pt,11.7pt)$) and ($(c)+(-11.6pt,13.2pt)$) .. ($(c)+(-13.6pt,16.2pt)$)}%
      \draw[black, line width=0.3pt] \leader node[lab, anchor=south east, inner sep=0.5pt] {$\mathbf{p}_{uvw}$};
    \end{scope}
  \end{scope}
\end{tikzpicture}
    \caption{Splitting of mesh elements.}
    \label{fig:split}
  \end{minipage}}
  \vspace{-1.3\baselineskip}
\end{wrapfigure}
\paragraph{Split at Edges} We then split the ambiguous mesh elements according to fixed templates as shown in Figure~\ref{fig:split}. A triangle with vertices belonging to two different leaves becomes one triangle on the side of the lone leaf point and two triangles on the other side, and a corner triangle becomes a fan of six triangles around $\mathbf{p}_{uvw}$.

\paragraph{Refine and Relax} We then do a series of clean-up steps. We split edges longer than two cells of the base grid (or $4/3$ cells along sharp features~\cite{botsch2004remeshing}), flip edges to remove thin triangles~\cite{dyer2007delaunay}, apply relaxation near sharp edges~\cite{botsch2010polygon}, and repair inverted (\textit{i.e.}, wrong normal) mesh elements~\cite{hoppe1993mesh,escobar2003simultaneous,garanzha2021foldover}.

\paragraph{Mesh Result} Meshing with feature extraction returns a single triangle mesh per solid with labels:

\par\vspace{\codeabove}\noindent\begin{minipage}{\columnwidth}
\codefile{meshing.py}
\begin{lstlisting}[style=tcad, language=tcadpy, morekeywords={[1]mass_properties,compute_volume,compute_surface_area,visualize}]
MeshResult = prog.feature_mesh(resolution=48)
\end{lstlisting}
\end{minipage}\par\medskip

\noindent where each triangle mesh element has one, each edge one or two, and each point one, two, three or more face labels. As described earlier, face labels are assigned from persistent atomic labels that do not depend on parameters $\boldsymbol{\theta}$, only on the defined structure of the \ac{csg} program $T$.

\paragraph{Differentiability} Since the meshing involves discrete steps such as splitting of cells, we compute the mesh with the gradients relative to $\boldsymbol{\theta}$ detached, then reattach gradients in a separate step. We do this by evaluating the field once more at the final mesh with gradients enabled, \textit{i.e.}, $\partial \mathbf{p}_i / \partial \boldsymbol{\theta}$ is attached to each mesh vertex by implicit differentiation~\cite{remelli2020meshsdf,osher1988fronts}. To get correct gradients at edges and corners, we can not simply backpropagate at these locations $\mathbf{p}_i$. This is because edges and corners adhere to multiple faces and, therefore, the gradients on edges and corners are ill-defined. Instead, we use the following technique on the entire mesh. Since every mesh element $k$ lies on a single face $v$, we can safely compute the normal $\nabla f_v(\mathbf{c}_k) = \nabla F(\mathbf{c}_k)$ and sensitivity $\partial f_v(\mathbf{c}_k) / \partial \boldsymbol{\theta}$ at the element centroids $\mathbf{c}_k$. Then, since we are interested in the gradients at nodes $\mathbf{p}_i$, and only in the component normal to the surface, we solve the following system over the elements $\mathcal{N}(i)$ adjacent to $\mathbf{p}_i$:
\begin{equation*}
  \nabla F(\mathbf{c}_k) \cdot \frac{\partial \mathbf{p}_i}{\partial \boldsymbol{\theta}} = -\frac{\partial F}{\partial \boldsymbol{\theta}}(\mathbf{c}_k) \quad \text{for all } k \in \mathcal{N}(i)
\end{equation*}
\par\noindent
\begin{minipage}[c]{\dimexpr 0.6\columnwidth-6mm\relax}
\noindent Typically, a node $\mathbf{p}_i$ is bordered by 6 triangular elements, \textit{i.e.}, this system usually has 6 equations. It is usually underdetermined, with rank 1 for nodes in a face, rank 2 for nodes on an edge as shown in Figure~\ref{fig:surface_gradient}, and rank 3 on corners. We solve the system with least squares similar to \ac{dc}~\cite{ju2002dual} with a small minimum-distance regularizer to ensure invertibility of the system. Note that, usually, $\lVert \nabla F \rVert = 1$.
\end{minipage}\hfill
\begin{minipage}[c]{0.4\columnwidth}
  \centering
  \includegraphics[scale=0.318]{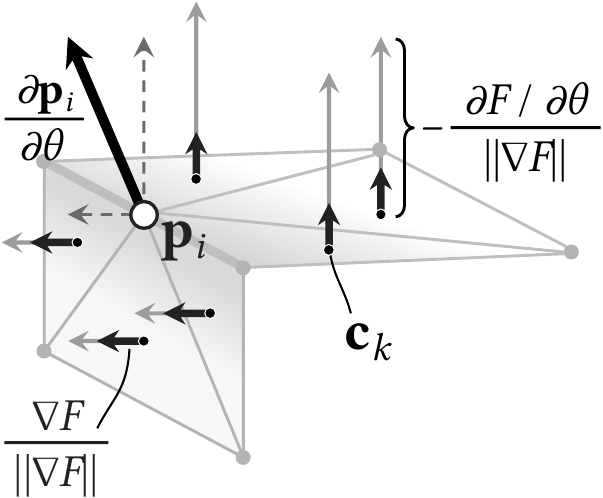}%
  \captionof{figure}{Least squares solve to determine the gradient $\partial \mathbf{p}_i / \partial \boldsymbol{\theta}$ for a mesh vertex on a sharp feature edge.}
  \label{fig:surface_gradient}
\end{minipage}\par

\paragraph{Physical Properties} Since the mesh is differentiable with respect to the parameters, so are quantities derived from it. For example, mass properties (mass, center of gravity, inertia), volume, and surface area can be evaluated as follows:

\par\vspace{\codeabove}\noindent\begin{minipage}{\columnwidth}
\codefile{properties.py}
\begin{lstlisting}[style=tcad, language=tcadpy, morekeywords={[1]mass_properties,compute_volume,compute_surface_area,visualize}, morecomment={[l]{\#}}, commentstyle=\color{codeInk}]
MeshResult = prog.mesh()  # one mesh per body
m = prog.mass_properties()  # meshes each part itself
V = prog.compute_volume(MeshResult)  # [B] per body
A = prog.compute_surface_area(MeshResult)
\end{lstlisting}
\end{minipage}\par\medskip

\nsection{Solid-to-Solid Interference Checking}\label{sec:interference}

Differentiable interference measures are common in robotics~\cite{ratliff2009chomp, zucker2013chomp}, design optimization~\cite{dunn2024noninterference, fletcher2026noninterference}, and physics simulation~\cite{macklin2020sdfcontact}. But these approaches use an explicit representation of the surface of one body (A) in the form of points or mesh elements and evaluate it in the signed distance field of the other body (B). In our case, both bodies are available as fields, and zero-level set extraction would add an extra step and possibly incur a discretization loss. Instead, we directly discretize the volume in which the bodies can interfere, based on the fields of both bodies. We use an octree to avoid the cubic cost of fine resolutions. Here, in solid-to-solid interference checking, we only use the composite fields $F_A$ and $F_B$ of the two bodies and make no use of subfields $f_v$ and margins $m_v$. The constraint is declared in the YAML \ac{dsl}, similar to face-to-face constraints (Section~\ref{sec:face-constraints}), except that here entire solids are referenced:

\par\vspace{\codeabove}\noindent\begin{minipage}{\columnwidth}
\codefile{interference.yaml}
\begin{lstlisting}[style=tcad, language=tcadyaml]
constraints:
  b_clear: {type: interference, bodies: [b, a],
            clearance: 0.05, resolution: 32}
\end{lstlisting}
\end{minipage}\par\medskip

\noindent This check returns a scalar inequality $Q_{AB}$ per pair $A$-$B$. $Q_{AB}$ is zero when the bodies do not interfere and positive when they do. The \tcode{resolution} argument controls the number of cells per axis at the finest level of the octree. The optional \tcode{clearance} $c$ is an extra gap to maintain between the bodies, which we implement by inflating each body by half of it, \textit{i.e.}, by using the fields $F_A - c/2$ and $F_B - c/2$. The constraint can then be evaluated online for a batch of geometries like:

\par\vspace{\codeabove}\noindent\begin{minipage}{\columnwidth}
\codefile{optimization.py}
\begin{lstlisting}[style=tcad, language=tcadpy, basewidth=0.565em]
Q_ab = prog.with_params(b_x=b_x).evaluate_interferences()
\end{lstlisting}
\end{minipage}\par\medskip

\noindent Internally, the metric $Q_{AB}$ consists of two terms, each with its own strengths.

\paragraph{Integral Over Interference Depth} The first term integrates the interference depth over the search domain:
\begin{equation*}
  V_{AB} = \int_{\Omega} \frac{(-F_A)^{+}\,(-F_B)^{+}}{s \cdot \tanh\!\big(((-F_A)^{+} + (-F_B)^{+})/s\big)}\,\mathrm{d}\mathbf{x}
\end{equation*}
where $(\cdot)^+ = \max(\cdot, 0)$, $\Omega$ is the search domain (the bounds of the program), and $s$ is the final cell width of the octree. Here, $(-F_A(\mathbf{x}))^+$ is the depth of a point inside body A, and zero outside.

\begin{figure}[!ht]
  \centering
  \input{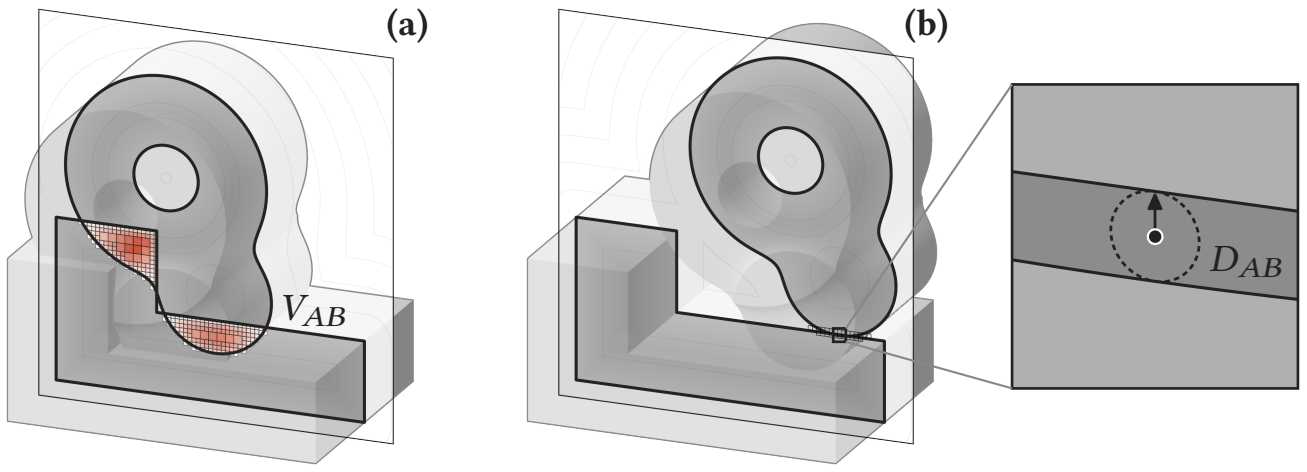}
  \caption{Interference metric. (a): integral $V_{AB}$ over octree cells. (b): deepest point search for $D_{AB}$ in octree cells, which detects shallow interference.}
  \label{fig:interference}
\end{figure}

We arrived at this integrand after experimenting with several simpler forms. It has four properties we found necessary in practice: (i) It is monotone so that more interference strictly increases $V_{AB}$. (ii) It is zero when there is no interference because $(-F_A)^+ (-F_B)^+ = 0$ for every point that is not inside both bodies simultaneously. (iii) For shallow interference, the integrand is approximately $(-F_A)^+ (-F_B)^+ / \allowbreak ((-F_A)^+ + (-F_B)^+)$ which is linear in depth. This avoids vanishing gradients near zero interference. (iv) For large penetration depths, $\tanh \approx 1$ prevents the integrand from saturating. Thanks to this, a thin wall B deep inside a body A still provides a useful restoring signal. Figure~\ref{fig:interference}a) shows how, in practice, $V_{AB}$ is integrated using an octree in interference regions.

\paragraph{\normalfont\itshape Why not just integrate the interference volume?} This would only provide gradient at the boundary of the interference volume, making it sensitive to discretization and other failure modes (\textit{e.g.}, no restoring gradient when one solid lies fully inside the other).

\paragraph{Octree} We evaluate the integral on an octree, which requires far fewer evaluations of $T$ than a dense grid. A cell $C$ with center $\mathbf{x}_C$ and half-diagonal $r_C$ is split when it can contain a point of $A \cap B$ and a surface of A or B:
\begin{equation*}
  \begin{aligned}
    \max\big(F_A(\mathbf{x}_C),\, F_B(\mathbf{x}_C)\big) &\leq L \cdot r_C \quad \text{and} \\
    \min\big(\lvert F_A(\mathbf{x}_C)\rvert,\, \lvert F_B(\mathbf{x}_C)\rvert\big) &\leq L \cdot r_C
  \end{aligned}
\end{equation*}
where we use $L = 1.2$ as a conservative Lipschitz bound. Due to this global search, $V_{AB}$ does not miss interference within the search domain that is larger than a cell. However, this approach is unsuitable for detecting small interference, since this would require an arbitrarily fine octree resolution.

\paragraph{Deepest Interference} The second term resolves this issue by measuring the depth of the deepest point that is inside both bodies:
\begin{equation*}
  D_{AB} = \Big( -\mathop{\widetilde{\min}}\limits_{\mathbf{x} \in \Omega}\, \max\big(F_A(\mathbf{x}), F_B(\mathbf{x})\big) \Big)^{+}
\end{equation*}
where, in practice, the minimum over $\Omega$ is found by using the octree cells from $V_{AB}$ as seeds and running a first-order solve that is bounded within each seed cell. We then combine the depths found in these cells into a depth-weighted mean (for continuous gradients) denoted as $\widetilde{\min}$, which is dominated by the deepest cell shown in Figure~\ref{fig:interference}b). Unlike $V_{AB}$, this term is exact for interference smaller than a cell, independent of the octree resolution.

\paragraph{\normalfont\itshape Why not use this term alone?} Of course, one could circumvent the octree entirely, seed random points, and only use $D_{AB}$. However, we found that, first, a global search from random seeds is susceptible to local minima, and, second, there are many situations where $D_{AB}$ exhibits vanishing gradients, especially when a solid A penetrates a thin-walled object B. Then, $D_{AB}$ is bounded by half the wall thickness of B, so no movement of A improves it. $V_{AB}$ instead provides a useful gradient in this case as described in (iv).

\paragraph{Metric} The two terms are then added like:
\begin{equation*}
  Q_{AB} = V_{AB} + s^3 D_{AB}
\end{equation*}
where the factor $s^3$ synchronizes units (since $V_{AB}$ is the volume integral of a depth), and effectively makes the second term act like a single additional octree cell at depth $D_{AB}$.

This metric can also enforce that a part is fully contained within another by measuring its interference with the inverse of the enclosing solid. Additionally, interference can also be checked along a motion path, \textit{e.g.}, for the insertion of a part during assembly (Section~\ref{sec:cs-robot}). This constraint must reference a declared path (linear, Bézier, or B-spline) with explicit parameters:

\par\vspace{\codeabove}\noindent\begin{minipage}{\columnwidth}
\codefile{interference.yaml}
\begin{lstlisting}[style=tcad, language=tcadyaml, morekeywords={[1]plane,axis,min,max,offset,control_points,curve,density},alsoletter={.}, morekeywords={[2]import,curves,bracket,bracket.bracket,plate,boss_circle,boss,cap,cap.cap,arch,dome,block,b_slides},moreemph={boss_r,\$boss_r}]
paths:
  slide: {type: linear, shape: b,
          translate_by: [1, 0, 0]}
constraints:
  b_slides: {type: interference, bodies: [b, a],
             resolution: 32, path: slide}
\end{lstlisting}
\end{minipage}\par\medskip

\noindent In this case, we evaluate the integration using a \textit{hexadecatree} to account for the additional dimensions of the body's location along the path. Currently, only one body at a time can move. 

\paragraph{Differentiability} We do not backpropagate through the octree or the search. Instead, $Q_{AB}$ is differentiated at the found cells and points. For $V_{AB}$, no boundary term is needed because the integrand vanishes on the outline of the interference region.

\nsection{Case Studies}\label{sec:case-studies}

Below, we provide three brief demonstrations of TorchCAD's capabilities in statistical tolerancing, optimization with differentiable simulators, and co-design between design and assembly.  

\nsubsection{Differentiable Optimization of Tolerance Stack-Up}\label{sec:cs-tolerancing}

Any manufactured part inevitably deviates from its nominal dimensions. In multi-part assemblies, assemblability and functional requirements rely on a non-trivial geometric interplay between these deviations (typically referred to as a \textit{tolerance stack-up} or \textit{loop}). In statistical tolerancing~\cite{hong2002comprehensive}, manufacturing deviations are treated as random variables (specified by tolerances $\sigma$) in order to analyze~\cite{chase1991survey} and optimize~\cite{hong2002comprehensive} tolerance stack-ups. Optimization is typically in the form of tolerance allocation: find the loosest possible tolerances (and thus lowest manufacturing cost), subject to functional requirements.

Typically, tolerance stack-ups are modeled in one of two ways. First, analytical methods such as root sum squares~\cite{chase1991survey}, the method of moments~\cite{evans1975statistical}, or FORM~\cite{hasofer1974exact} approximate the stack-up with a low-order expansion around a single design point. These are cheap and provide sensitivities in closed form, but are not suited to strongly nonlinear stack-ups, \textit{e.g.}, with interacting tolerances or deviation-dependent mating of parts.

To avoid these assumptions, Monte Carlo (MC) sampling draws deviations randomly, and each sampled assembly is solved (\textit{e.g.}, for its face-to-face mates) and checked against functional requirements on a simplified model derived from \ac{brep} geometry. Then, the failure probability is estimated with the fraction of samples which do not satisfy these requirements:
\begin{equation*}
  P_f \approx \frac{1}{N} \sum_{i=1}^{N} \mathbf{1}\{g(\mathbf{d}_i) \le 0\}
\end{equation*}
where $g(\mathbf{d}_i) \le 0$ marks a sampled assembly $\mathbf{d}_i$ that fails. MC is standard in industrial tools~\cite{dcs2026threedcs,siemens2026variationanalysis}, but these simplified models typically provide no gradients w.r.t.\ nominal design parameters $\boldsymbol{\theta}$ and tolerances $\sigma$. MC-based tolerance allocation therefore relies on gradient-free optimizers such as genetic algorithms~\cite{lee1993optimal,hallmann2020tolerance}, on surrogate models~\cite{roth2024accelerating}, or on obtaining gradients via finite differences, all of which scale poorly with the number of tolerances.

\begin{figure}[!ht]
  \centering
  \input{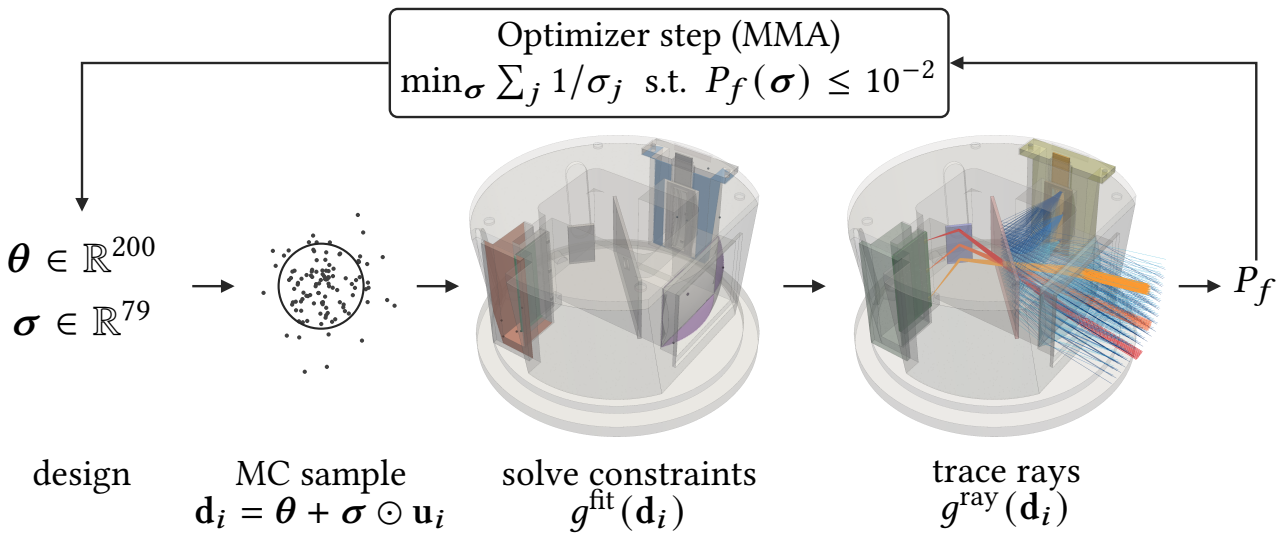}
  \caption{Tolerance allocation for LiDAR module. MC sampling of random deviations, with subsequent parallel assembly mate solve and ray tracing. Optimization of $\sigma$ (loosest tolerances that satisfy a maximum failure probability $P_f \le 10^{-2}$). $P_f$ can be backpropagated through the geometry checking due to TorchCAD's differentiability.}
  \label{fig:tol_diagram}
\end{figure}

\begin{figure*}[b]
  \centering
  \includegraphics[width=\textwidth, trim=0 0 13.3bp 0, clip]{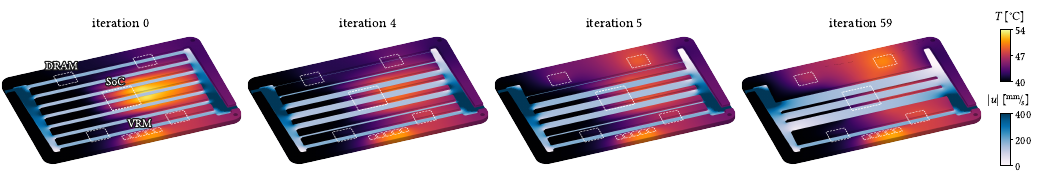}
  \addtocounter{figure}{1}%
  \caption{Cold plate optimization. TorchCAD naturally handles topology changes, here the closure of channels 7, 6 and 2 between iterations 5 and 9.}
  \label{fig:coldplate}
\end{figure*}
\addtocounter{figure}{-2}%

\paragraph{LiDAR Case Study} Here, we demonstrate how TorchCAD can be applied to an application ill-covered by current tools: tolerance allocation for a non-linear, high-dimensional tolerance stack-up of a LiDAR optical module~\cite{pennecot2014lidar}. The assembly has four components which are seated 3-2-1~\cite{cai1996deformable} by face mates (as described in Section~\ref{sec:face-constraints}) with an LM solver~\cite{levenberg1944method,marquardt1963algorithm}. Then, light rays are traced through the assembled module (via the TorchCAD function \tcode{prog.ray_cast()}). A design is classified as ``failure'' if the assembly is not resolvable or if it violates a functional requirement (\textit{e.g.}, Tx beam that misses pointing target or clips the aperture, or Rx receiving spot that is too large or off the detector). The estimated failure probability, which acts as a constraint in the overall optimization as shown in Figure~\ref{fig:tol_diagram}, is then differentiated with respect to the tolerances:
\begin{equation}\label{eq:pf-chain}
  \frac{\partial P_f}{\partial \sigma_j} \approx -\frac{1}{N\tau} \sum_{i=1}^{N} \mathcal{S}'\!\left(-\frac{g(\mathbf{d}_i)}{\tau}\right) \frac{\partial g(\mathbf{d}_i)}{\partial d_j}\, u_{ij}
\end{equation}
\begin{sloppypar}\noindent where $\mathcal{S}$ is a sigmoid (due to smoothing with $\tau$), and $g(\mathbf{d}_i) = \min\big(g^\text{fit}(\mathbf{d}_i), g^\text{ray}(\mathbf{d}_i)\big)$ is the overall continuous failure classifier. $\partial g / \partial d_j$ is obtained via backpropagation through the ray casting and via the implicit function theorem~\cite{krantz2013implicit} at the mate solution. In TorchCAD, backpropagation only adds negligible compute compared to the forward computations on geometry (\textit{e.g.}, the search for evaluation points $\mathcal{X}_i, \mathcal{X}_j$ for face mates as described in Section~\ref{sec:point-sets}, which is not backpropagated through). MC also benefits strongly from GPU-parallel evaluation of a batch of designs at once.\end{sloppypar}

\begin{figure}[!ht]
  \centering
  \definecolor{mmaLR1}{rgb}{0.988,0.606,0.485}%
\definecolor{mmaLR4}{rgb}{0.404,0.000,0.051}%
\definecolor{mmaAD1}{rgb}{0.652,0.806,0.894}%
\definecolor{mmaAD4}{rgb}{0.031,0.188,0.420}%
\pgfplotsset{
  mma panel/.style={
    width=92.9pt, height=80pt, scale only axis,
    xmin=-1.5, xmax=31.5, xtick={0,10,20,30},
    xlabel={iteration},
    font=\tiny, axis line style={line width=0.4pt},
    every tick/.style={black, line width=0.4pt},
    major tick length=1.5pt, minor tick length=0.9pt,
    tick align=outside, xtick pos=bottom, ytick pos=left,
    ymajorgrids, major grid style={line width=0.3pt, black!31, opacity=0.3},
    xlabel style={yshift=2.5pt}, ylabel style={yshift=-3pt},
    xticklabel style={yshift=1pt}, yticklabel style={xshift=1pt},
    clip mode=individual,
  },
  mma raw/.style={line width=0.35pt, opacity=0.3, forget plot},
  mma avg/.style={line width=0.75pt},
}
\begin{tikzpicture}
  \begin{axis}[mma panel, name=L,
      ymin=38.958, ymax=98.076, ytick={40,50,...,90},
      ylabel={Manufacturing cost \scalebox{0.65}{$\sum_j 1/\sigma_j$}},
      legend style={draw=none, fill=none, font=\fontsize{4.2}{4.8}\selectfont, at={(0.98,0.985)}, anchor=north east,
        row sep=-1.6pt, inner sep=0.5pt},
      legend cell align=right, legend plot pos=right,
      legend image code/.code={\draw[#1] (0pt,0.12ex) -- (5pt,0.12ex);}]%
    \addplot[mma raw, mmaLR1] table[x=it, y=lr1k_raw, col sep=comma] {figures/art/lidar3d_mma/left.csv};
    \addplot[mma raw, mmaLR4] table[x=it, y=lr4k_raw, col sep=comma] {figures/art/lidar3d_mma/left.csv};
    \addplot[mma raw, mmaAD1] table[x=it, y=ad1k_raw, col sep=comma] {figures/art/lidar3d_mma/left.csv};
    \addplot[mma raw, mmaAD4] table[x=it, y=ad4k_raw, col sep=comma] {figures/art/lidar3d_mma/left.csv};
    \addplot[mma avg, mmaAD1] table[x=it, y=ad1k_smooth, col sep=comma] {figures/art/lidar3d_mma/left.csv};
    \addplot[mma avg, mmaAD4] table[x=it, y=ad4k_smooth, col sep=comma] {figures/art/lidar3d_mma/left.csv};
    \addplot[mma avg, mmaLR1] table[x=it, y=lr1k_smooth, col sep=comma] {figures/art/lidar3d_mma/left.csv};
    \addplot[mma avg, mmaLR4] table[x=it, y=lr4k_smooth, col sep=comma] {figures/art/lidar3d_mma/left.csv};
    \legend{Autograd via TorchCAD{,} $N = 1$k, Autograd via TorchCAD{,} $N = 4$k,
      Likelihood ratio{,} $N = 1$k, Likelihood ratio{,} $N = 4$k}
  \end{axis}
  \begin{axis}[mma panel, name=R, at={($(L.east)+(34pt,0)$)}, anchor=west,
      ymin=0, ymax=3.5882,
      ytick={0, 1.1111, 2.1111, 3.1111},
      yticklabels={0\%, 10\%, 100\%, 1000\%},
      minor ytick={1.4121,1.5882,1.7132,1.8101,1.8893,1.9562,2.0142,2.0654,%
                   2.4121,2.5882,2.7132,2.8101,2.8893,2.9562,3.0142,3.0654,%
                   3.4121,3.5882},
      ylabel={Relative \scalebox{0.65}{$P_f$} violation\ \raisebox{0.45ex}{\scalebox{0.66}{$(P_f - P^*)$}}\kern-0.14em\raisebox{-0.4ex}{\rotatebox[origin=c]{-27}{\scalebox{1}[1.4]{/}}}\kern-0.14em\raisebox{-0.7ex}{\scalebox{0.66}{$P^*$}}},
      ylabel style={align=center, yshift=-1.5pt}]
    \addplot[mma raw, mmaLR1] table[x=it, y=s_lr1k_raw, col sep=comma] {figures/art/lidar3d_mma/right.csv};
    \addplot[mma raw, mmaLR4] table[x=it, y=s_lr4k_raw, col sep=comma] {figures/art/lidar3d_mma/right.csv};
    \addplot[mma raw, mmaAD1] table[x=it, y=s_ad1k_raw, col sep=comma] {figures/art/lidar3d_mma/right.csv};
    \addplot[mma raw, mmaAD4] table[x=it, y=s_ad4k_raw, col sep=comma] {figures/art/lidar3d_mma/right.csv};
    \addplot[mma avg, mmaLR1] table[x=it, y=s_lr1k_smooth, col sep=comma] {figures/art/lidar3d_mma/right.csv};
    \addplot[mma avg, mmaLR4] table[x=it, y=s_lr4k_smooth, col sep=comma] {figures/art/lidar3d_mma/right.csv};
    \addplot[mma avg, mmaAD1] table[x=it, y=s_ad1k_smooth, col sep=comma] {figures/art/lidar3d_mma/right.csv};
    \addplot[mma avg, mmaAD4] table[x=it, y=s_ad4k_smooth, col sep=comma] {figures/art/lidar3d_mma/right.csv};
  \end{axis}
\end{tikzpicture}%
  \caption{Optimization in Figure~\ref{fig:tol_diagram} with 30 MMA~\cite{svanberg1987method} iterations. Chain rule through TorchCAD (blue) provides usable gradients, while for non-differentiable geometry a noisy likelihood-ratio estimator must be used.}
  \label{fig:lidar}
\end{figure}
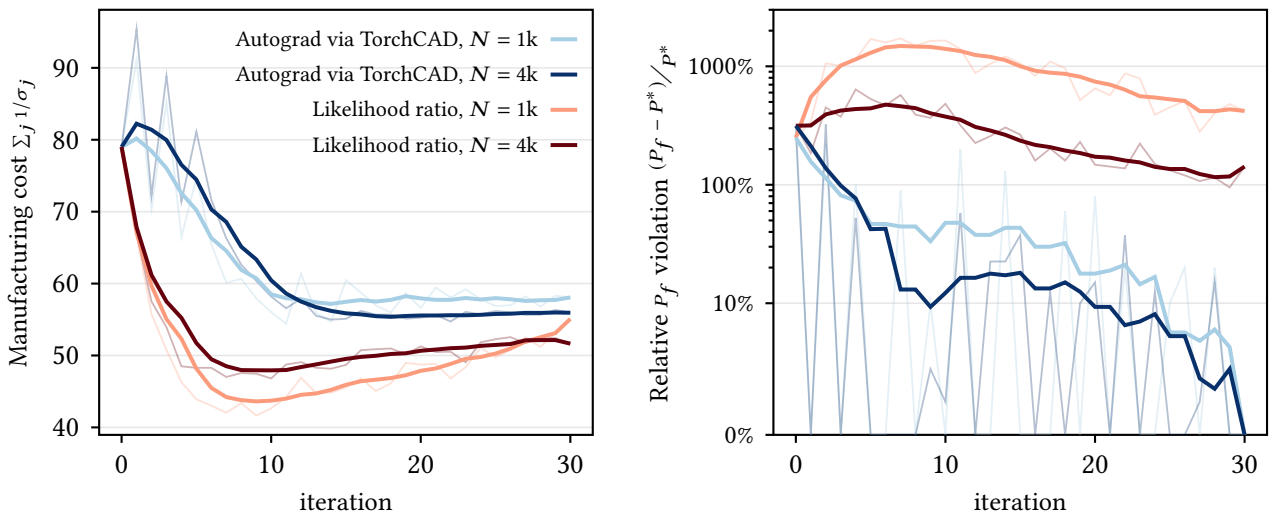

\paragraph{Comparison.} We compare backpropagation through TorchCAD with a likelihood-ratio estimator~\cite{glynn1990likelihood,kleijnen1996optimization}:
\begin{equation}\label{eq:pf-lr}
  \frac{\partial P_f}{\partial \sigma_j} \approx \frac{1}{N} \sum_{i=1}^{N} \mathbf{1}\{g(\mathbf{d}_i) \le 0\}\, \frac{u_{ij}^2 - 1}{\sigma_j}
\end{equation}
Figure~\ref{fig:lidar} shows that, when gradients are obtained via the chain rule with TorchCAD, as in Equation~\eqref{eq:pf-chain}, the optimization reaches the target of $P_f$ within 30 iterations, whereas the likelihood-ratio gradients (Equation~\eqref{eq:pf-lr}) are noisy~\cite{mohamed2020monte} and therefore the optimizer remains stuck at large violations.

\addtocounter{figure}{1}%

\nsubsection{Geometry Generation for Differentiable Simulators}\label{sec:cs-simulators}

In engineering, many designs are optimized against a physics simulation. Gradients of simulation objectives with respect to the design are classically obtained via the adjoint method, at the cost of roughly one additional solve, independent of the number of design variables. This makes gradient-based optimization particularly suited to high-dimensional problems~\cite{pironneau1974optimum,jameson1988aerodynamic,giles2000introduction}. More recently, simulators have also been implemented in automatic differentiation frameworks such as PyTorch~\cite{paszke2019pytorch} or JAX~\cite{bradbury2018jax}, \textit{e.g.}, Jax Fluids~\cite{bezgin2023jaxfluids}, TorchFEM~\cite{meyer2025torchfem} and JaxFEM~\cite{xue2023jaxfem}, or, for FEniCS, dolfin-adjoint~\cite{farrell2013automated}. These solvers usually do not handle geometry generation itself. For this, there are two options. (i) Parametric \ac{brep} CAD provides human-interpretable design parameters (\textit{e.g.}, ``width of fluid channel 7'') and named faces. As described earlier, shape gradients can be obtained via design velocities~\cite{robinson2012optimizing} or by differentiating the kernel itself~\cite{banovic2018algorithmic}, but \ac{brep} remains brittle to topology changes. (ii) Density-based and level-set topology optimization~\cite{bendsoe2003topology,allaire2004structural,wang2003level} naturally handles topology changes and is natively differentiable~\cite{sigmund2001ninetynine}. However, these methods typically operate on a field without human-interpretable design parameters, straightforward methods to constrain designs (\textit{e.g.}, to faces that are manufacturable) or referenceable faces and edges. Instead, TorchCAD combines strengths from both approaches. It handles topology changes robustly and is differentiable, but offers the features classically reserved to \ac{brep}.

\begin{figure}[H]%
  \centering
  \input{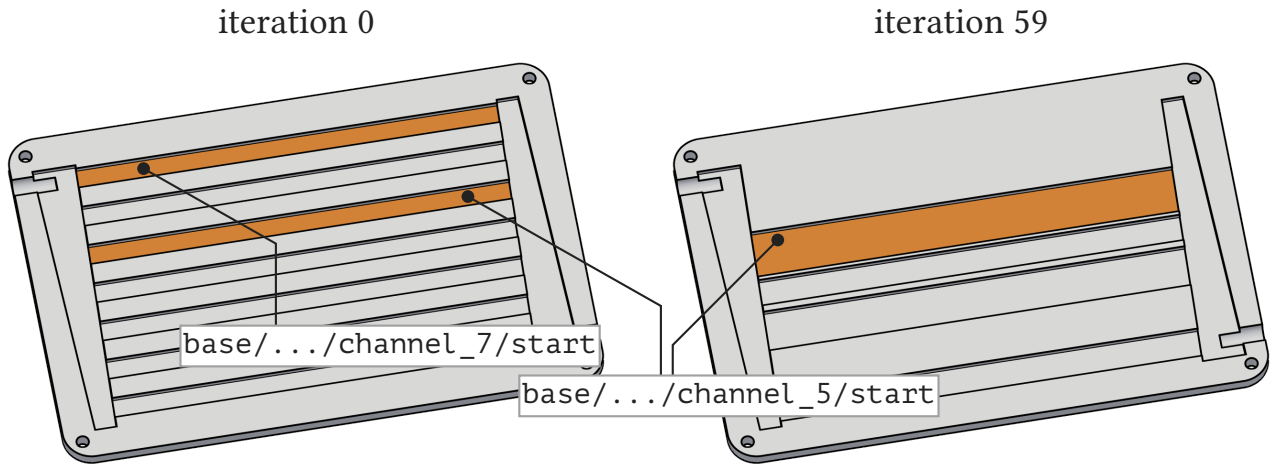}
  \caption{Persistent face naming before and after topology changes. TorchCAD does not suffer from the persistent naming problem since face names are derived statically from tree leaves. In this case ``start'' refers to the start face of an extrude, which was used to cut these fluid channels.}
  \label{fig:coldplate_faces}
\end{figure}

\paragraph{Cold Plate Case Study} Figure~\ref{fig:coldplate} shows the optimization of a parallel-channel cold plate. Free design parameters are the widths $w_1, \dots, w_7$ of the coolant channels. We model the coolant as a 2.5D Hele-Shaw flow~\cite{heleshaw1898flow}. The plate is meshed by isosurface stuffing~\cite{labelle2007isosurface} using \tcode{prog.volume_mesh()} and solved for steady heat conduction with TorchFEM~\cite{meyer2025torchfem}. We minimize the power-weighted mean chip temperature $J = \sum_c P_c \bar{T}_c / \sum_c P_c$ at constant coolant volume, where $P_c$ is the power of chip $c$ and $\bar{T}_c$ its mean temperature. In this example, the objective provides a strong incentive to cool the SoC due to its high power output. In conjunction with the constant coolant volume constraint, this objective causes channels further away from the SoC to \textit{close entirely}.\footnote{To avoid channels narrower than mesh resolution, any channel width $w_i < 2$\,mm is closed in the optimizer update.} Figure~\ref{fig:coldplate_faces} illustrates how TorchCAD handles changing topology naturally, including persistent face naming that is independent of topology.

\begin{figure}[H]%
  \centering
  \includegraphics[width=\columnwidth]{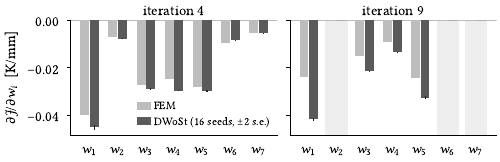}
  \caption{FEM and DWoSt gradients of the physics objective with respect to the channel widths at constant coolant temperature. Once channels 2, 6, and 7 are closed, they provide no gradient.}
  \label{fig:coldplate_grads}
\end{figure}

\paragraph{Mesh-Free Solvers} Implicits are also naturally suited to mesh-free solvers, such as Differentiable Walk on Stars for thermal simulations~\cite{sawhney2023walk,miller2024differential}. Figure~\ref{fig:coldplate_grads} compares the gradients obtained via differentiable isosurface stuffing and TorchFEM with DWoSt simulation directly on the \ac{sdf} representation before and after channel closure.

\nsubsection{Co-Optimization of Robotic Assembly and Part Design}\label{sec:cs-robot}

In our view, what is often neglected when parts undergo gradient-based optimization, and what is often only considered implicitly, is \textit{assemblability}: can a design even be assembled? Often, this leads to repeated loops between component-level design and assembly planning. However, it has been shown previously in both robotics and engineering design that optimizing motion and components in sequence is suboptimal compared to co-optimization~\cite{allison2014multidisciplinary,ha2018computational}. But jointly optimizing motion and the designs of the parts \textit{being manipulated} (as opposed to jointly optimizing the shape of the robots themselves~\cite{xu2021endtoend}) remains largely unexplored. Existing work modifies only either geometry given fixed motion~\cite{tozoni2021optimizing,morris2022cogeneration}, or assembly (sequence, trajectories, and grip) given fixed geometry~\cite{tian2024asap,tian2025fabrica}. (In line with this, differentiable robotics simulators~\cite{freeman2021brax,deepmind2026mjx,werling2021nimble} all treat components as rigid bodies with fixed primitive or mesh geometry.) Previous work by \citet{schlafly2026ondemand} combines assembly planning and component re-design, but does not (yet) account for swept-volume clearances, which were identified as a main cause of assembly failures.

\begin{figure}[t]
  \centering
  \input{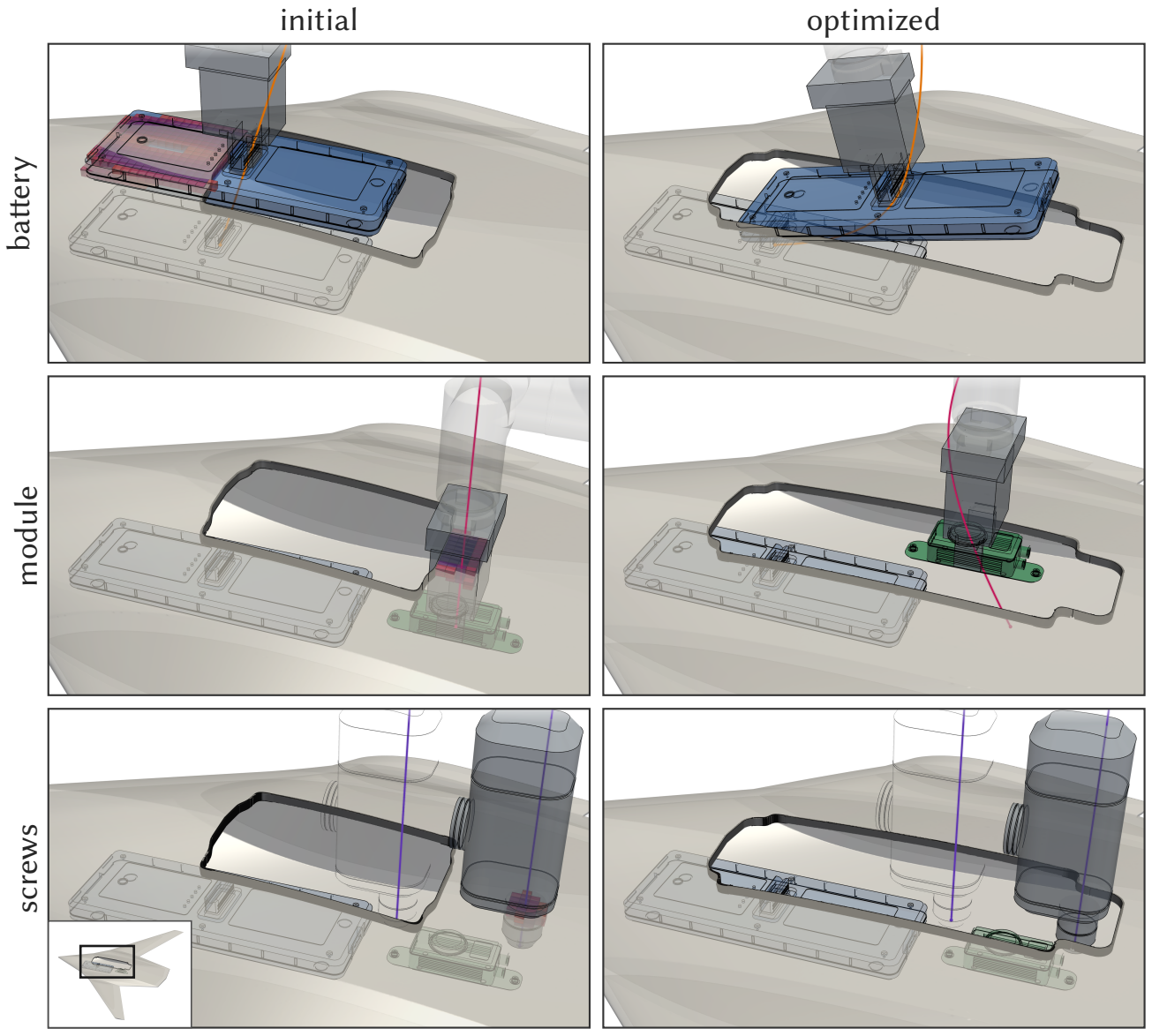}
  \caption{Co-design of a service hatch and robotic assembly for a blended-wing-body UAV.}
  \label{fig:uav-codesign}
\end{figure}

\paragraph{Design for Robotic Assembly Case Study} Here, we show how TorchCAD's interference-along-a-path metric can be used to co-optimize assembly trajectories and component geometry when physical objectives and assemblability are in direct competition. Figure~\ref{fig:uav-codesign} shows the service hatch of a blended-wing-body UAV, and a robotic control sequence for installing a battery, an avionics module and two screws through this hatch. For aerodynamic and structural reasons, the airframe should be as thin and the hatch as small as possible, which conflicts with interference-free installation of the battery and avionics. We use an augmented Lagrangian~\cite{hestenes1969multiplier,nocedal2006numerical} with Adam~\cite{kingma2015adam}  to co-optimize these. Constraints are evaluated using \tcode{prog.evaluate_interferences()} as described in Section~\ref{sec:interference}.

While we focus on robot arms here, swept interference can naturally also be checked for other tools or human hands, so we view this metric as a general assemblability check beyond robotic assembly.

\nsubsection{ML --- Training with Online Geometry Checking}\label{sec:cs-ml}

In previous work~\cite{aebersold2027glue} we have shown that training directly on differentiable geometry checks is roughly 2--3 orders of magnitude more efficient than learning assembly constraints from data. However, in this previous study we used custom, application-specific geometry checking. TorchCAD now generalizes this to arbitrary geometries and provides an expanded set of checks. For example, TorchCAD can be used as follows. During training, a network predicts the parameters for a batch of designs:

\par\vspace{\codeabove}\noindent\begin{minipage}{\columnwidth}
\codefile{train.py}
\begin{lstlisting}[style=tcad, language=tcadpy, morekeywords={[1]mass_properties,compute_volume,compute_surface_area,visualize}]
b_x, b_z = net(batch).split(1, dim=1)  # [B, 1]
design = prog.with_params(b_x=b_x, b_z=b_z)
\end{lstlisting}
\end{minipage}\par\medskip

\noindent All geometric checks are then evaluated for the whole batch:

\par\nopagebreak\vspace{\codeabove}\noindent\begin{minipage}{\columnwidth}
\codefile{train.py}
\begin{lstlisting}[style=tcad, language=tcadpy, morekeywords={[1]mass_properties,compute_volume,compute_surface_area,visualize}]
R = design.evaluate_constraints()
Q = design.evaluate_interferences()
\end{lstlisting}
\end{minipage}\par\medskip

\noindent with the residuals computed directly on GPU. Since these residuals are differentiable, they can then be used directly in a training loss:

\par\vspace{\codeabove}\noindent\begin{minipage}{\columnwidth}
\codefile{train.py}
\begin{lstlisting}[style=tcad, language=tcadpy, morekeywords={[1]mass_properties,compute_volume,compute_surface_area,visualize}]
loss = R['b_on_a'].equalities.square().sum() \
    + Q['b_clear'].inequalities.sum()
\end{lstlisting}
\end{minipage}\par\medskip

\noindent In our view, this will open up many exciting possibilities in ML for engineering. 

\nsection{Conclusion}\label{sec:conclusion}

In this paper, we present TorchCAD, a general, code-driven \ac{csg} CAD kernel. It offers \textbf{batched} (making it suitable to machine learning) and \textbf{differentiable} geometry checks, which run natively on GPU through PyTorch or a direct CUDA implementation. While it inherits the advantages of implicits (such as booleans that are unbreakable by construction and suitability for parallelization and automatic differentiation), it improves on previous implicit CAD kernels in some critical ways. \textbf{Referenceable faces and edges} allow for \textbf{differentiable face mates on implicit geometry} solely by evaluating intermediate states of the \ac{csg} tree. This enables, among other things, \textbf{gradient-based optimization of tolerance stack-ups} (case study in Section~\ref{sec:cs-tolerancing}). Our mesh extraction provides not only sharp edges but also \textbf{meshes with labeled faces and edges}. Because it is derived statically from the \ac{csg} tree and measured with a continuous winning margin, \textbf{face referencing is (i) stable across topologies} and is therefore robust to large parameter changes as shown in the case study in Section~\ref{sec:cs-simulators}, and (ii) \textbf{referenceable robustly in-code by LLMs since face and edge labels are derived statically from \ac{csg} structure.}  

Overall, we see TorchCAD as a first step towards a family of CAD kernels that are a native part of modern autograd-based machine learning and optimization workflows.

\nsubsection{Limitations}\label{sec:limitations}
Of course, TorchCAD v0.1 is not without limitations.

\paragraph{Compute} In general, we have found that implicits can be compute intensive due to the high number of points being evaluated, especially in mesh extraction. The use of octrees and our CUDA implementation partially resolve this, although the latter incurs short compile times of up to a few seconds for complex assemblies when the structure of the \ac{csg} program $T$ is modified. Compute times could be improved further by \textit{pruning the \ac{csg} tree itself} per region as done by Keeter~\cite{keeter2020massively} and \citet{barbier2025lipschitz}. Luckily, tree evaluations are highly parallel in most TorchCAD functionalities and will therefore benefit passively from likely future advances in GPUs. We intend to include more details about compute (and a comparison with \ac{brep}) in a future version of this paper.

\paragraph{Primitives and Capabilities} Apart from smooth boolean blends, we do not yet support fillets or chamfers, especially on individual edges. Since these are critical to engineering design, we consider this a major limitation which many other implicit kernels share~\cite{keeter2024libfive,leap712024picogk}. However, previous work has demonstrated restricting blends to a specific region by placing an additional ``blend'' solid~\cite{pasko2005bounded}. We suspect that our method for referencing and finding edges could provide a path forward on this issue (\textit{e.g.}, by solving for the position of the blend solid), although it is unclear to us whether this would repeat the robustness issues common in \ac{brep}.

General polygons and a 2D sketching tool are not yet implemented in TorchCAD, but these would be trivial to add.

\begin{figure}[!ht]
  \centering
  \input{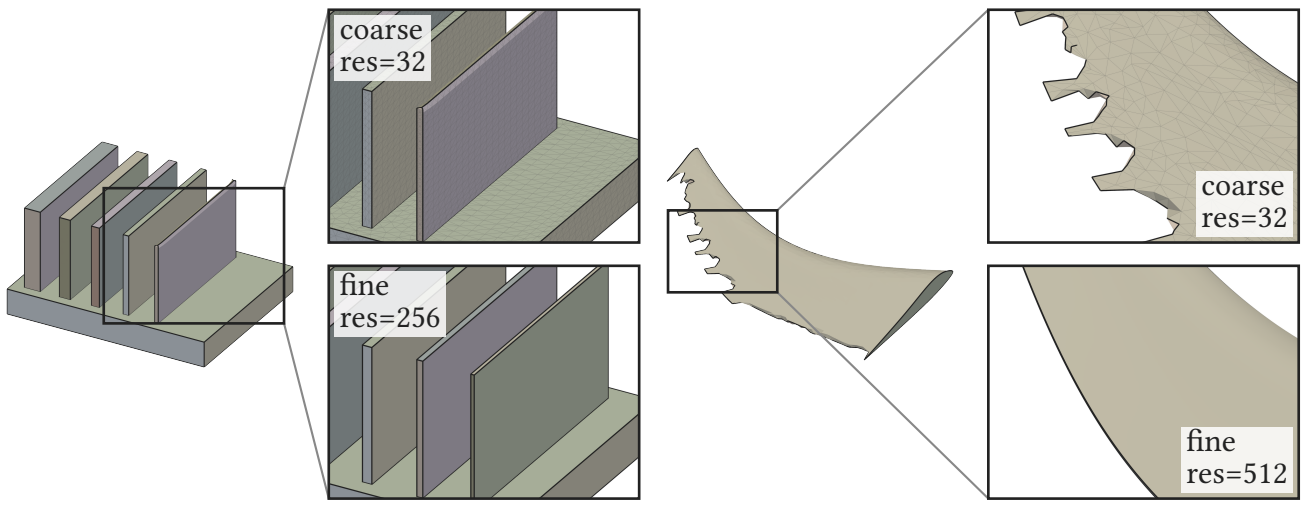}
  \caption{\tcode{prog.feature_mesh()} failures when the \acs{dmc} base mesh is extracted at low grid resolution. Features thinner than a grid cell can be missed entirely (left) or be fragmented (right).}
  \label{fig:low_resolution}
\end{figure}

\paragraph{Edge and Face Finding} The method for identifying faces and edges presented in Section~\ref{sec:meshing} relies on having a high-quality base mesh. In particular, fine features can only be resolved if the underlying mesh does not undersample them as shown in Figure~\ref{fig:low_resolution}, so for parts with fine features we rely on high resolution in the initial sparse \ac{dmc} extraction process. In the case of under-resolution, TorchCAD emits a warning which reports the affected region.

\paragraph{Face Referencing and Mates} Here, three major points remain. First, we currently only support face-to-face mates so far, with face-to-edge and edge-to-edge constraints still missing. Implementing these would involve evaluating the margins and transformed leaves of three (face-to-edge) or four (edge-to-edge) faces, respectively, and would be straightforward to implement.

Second, while TorchCAD naturally supports neural implicits, these are currently implemented as a single atomic primitive so that faces and edges cannot yet be identified. Supporting neural representations that model solids as fields of surface patches joined via \ac{csg}~\cite{guo2022nhrep,lin2025patchgrid} would be a natural extension.

And, third, because face labels are derived from atomic leaves, disconnected faces of the same atomic, \textit{e.g.}, a flat face split by a slot, share one label. This means that TorchCAD assigns \textit{stable, but not necessarily unique, face and edge labels.}

\paragraph{Differentiability} First, TorchCAD is differentiable with respect to parameters $\boldsymbol{\theta}$ \textit{given a parametrization and \ac{csg} tree structure $T$}. We cannot differentiate tree structure or parametrization (yet). Second, TorchCAD merely establishes that gradients are \textit{well-defined} (including at hard booleans such as $\min$ by deterministically selecting a sub-/supergradient), not that they are \textit{continuous} through hard booleans, across topology changes \textit{etc.}

\begin{figure}[!ht]
  \centering
  \input{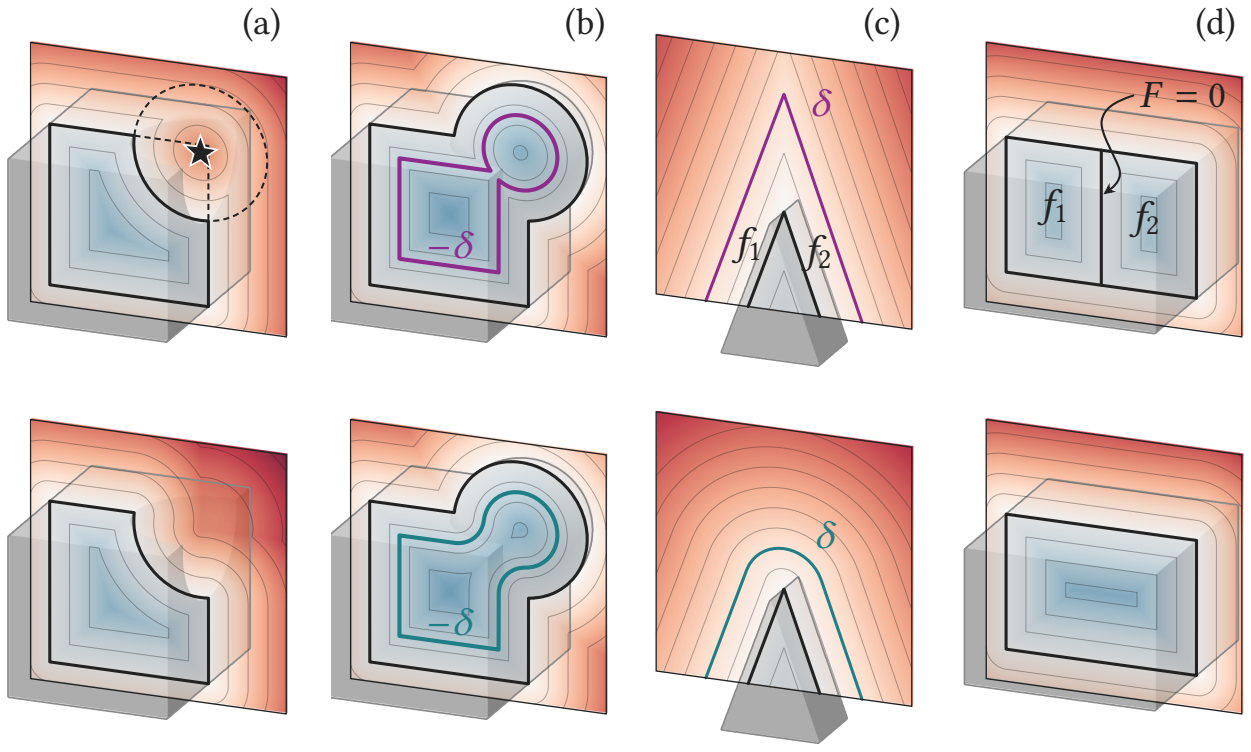}
  \caption{\acs{csg} operations lead to inexact signed distance fields. Top: field $F$ from \acs{csg}. Bottom: exact \acs{sdf}. (a) difference, with a local maximum of $F$ outside the solid ($\star$), (b) inward offset of a union, (c) outward offset of an intersection, (d) union of two solids that share a face.}
  \label{fig:pseudo_sdf}
\end{figure}

\paragraph{Distance Field} \ac{csg} operations on atomic \acp{sdf} do not preserve a true signed distance field~\cite{marschnerConstructiveSolidGeometry2023}. This can cause two types of issues. First, queries are susceptible to local extrema ($\star$ in Figure~\ref{fig:pseudo_sdf}a) and $\nabla F$ is not the true descent direction toward $\{F=0\}$. We address this by avoiding global descent-based searches on the field as described in Sections~\ref{sec:face-constraints} and~\ref{sec:interference} and by using conservative Lipschitz bounds. Second, level sets other than $\{F=0\}$ differ from those of a true \acs{sdf}, which affects operations that offset the surface, as shown in Figures~\ref{fig:pseudo_sdf}b and~\ref{fig:pseudo_sdf}c. In the union of two solids that share a face (Figure~\ref{fig:pseudo_sdf}d), $F$ is zero on that face. In this extreme case, any inward offset splits the solid in two.

\paragraph{Human Usability} TorchCAD geometry can currently only be created and edited via code, which we perceive as virtually unusable by humans. While we do provide a proto-GUI, it is at the moment mostly useful to view geometries and run some select commands. TorchCAD could certainly benefit from more intuitive ways to edit geometry such as visually aided primitive composition~\cite{ntop2026ntop63} or bidirectional edits~\cite{cascaval2022differentiable,keeter2024libfive}. Of course, this is a more fundamental question about future human-AI interaction since CAD editing is rapidly being automated by LLMs.

\nsubsection{Future Work}\label{sec:future-work}

We are particularly excited about one more future direction. Current reinforcement learning for CAD code uses sparse, outcome-level rewards, such as IoU or Chamfer distance to a target shape~\cite{kolodiazhnyi2026cadrille,guan2025cadcoder}. We suspect that the richer signal, \textit{i.e.}, gradients with respect to the parameters $\boldsymbol{\theta}$, of a differentiable kernel like ours could help LLMs learn both the parameters and the structure of CAD programs better.

\section*{Acknowledgements}

We want to especially thank Timothée Peter for the great discussions that led to some of the core insights around face and edge identification presented in this paper and Andrin Rehmann for the discussions around differentiability in general. We also thank Millicent Schlafly for the discussions and feedback surrounding robotic assembly.

This work was funded by the Swiss National Science Foundation (SNSF) under grant 2000-1-245867.

\bibliographystyle{ACM-Reference-Format-unsorted}
\bibliography{references}

\appendix
\section{Notation}\label{sec:notation}

\begin{table}[H]
  \caption{Notation.}
  \label{tab:notation}
  \fontsize{7}{8}\selectfont
  \setlength{\aboverulesep}{1.5pt}\setlength{\belowrulesep}{1.5pt}\setlength{\cmidrulewidth}{0.25pt}
\begin{tabular*}{\columnwidth}{@{}c@{\hspace{13pt}}l@{\extracolsep{\fill}}p{0.62\columnwidth}@{}}
\toprule
\addlinespace[5pt]
\multirow{6}{*}[0.8pt]{\rotatebox[origin=c]{90}{\fontsize{6}{6}\selectfont\textit{Geometry}}} & $\mathbf{x} \in \mathbb{R}^3$ & Spatial query point \\
 & $\boldsymbol{\theta} \in \mathbb{R}^p$ & Design parameters \\
 & $T$ & Program (\acs{csg} tree) of a solid \\
 & $F(\mathbf{x}, \boldsymbol{\theta})$ & Field of the solid \\
 & $S = \{F \le 0\}$ & Solid, with surface $\{F = 0\}$ \\
 & $X$, $\Theta$ & Batches of $N$ queries and $B$ parameter vectors \\
\addlinespace[4pt]
\multirow{6}{*}[0.8pt]{\rotatebox[origin=c]{90}{\fontsize{6}{6}\selectfont\textit{Tree}}} & $u, v, w$, $\mathcal{C}_v$ & Nodes of the tree, children of node $v$ \\
 & $f_v$, $\phi_v$ & Field at node $v$, atomic field of leaf $v$ \\
 & $\Pi$ & Boolean (min, max, smooth variants) \\
 & $\psi$ & Transform of a single child \\
 & $\Psi_v$ & Composed transform of leaf $v$ \\
 & $\mathcal{V}$ & Set of nodes whose fields $T$ returns \\
\addlinespace[4pt]
\multirow{5}{*}[0.8pt]{\rotatebox[origin=c]{90}{\fontsize{6}{6}\selectfont\textit{Attribution}}} & $v^*(\mathbf{x})$, $m_v(\mathbf{x}, \boldsymbol{\theta})$ & Active leaf at $\mathbf{x}$, winning margin of leaf $v$ \\
 & $c$, $c'$ & Child of $\Pi$ on the path of $v$, and its sibling \\
 & $\operatorname{sgn}(\Pi)$ & $+1$ for min, $-1$ for max \\
 & $r_\Pi$ & Blend radius of a smooth boolean \\
 & $\Gamma_v$, $E_{vw}$ & Face of leaf $v$, edge between leaves $v$ and $w$ \\
\addlinespace[4pt]
\multirow{4}{*}[0.8pt]{\rotatebox[origin=c]{90}{\fontsize{6}{6}\selectfont\textit{Constraints}}} & $\mathcal{X}_v$ & Point set on the face of leaf $v$ \\
 & $\bar{\mathbf{x}}_v$, $\mathbf{x}_v^*$ & Mean of $\mathcal{X}_v$, closest-pair point \\
 & $R_{vw}$, $M_{vw}$ & Constraint residual, exposure \\
 & $\mathbf{n}_v$, $\mathbf{a}_v$ & Normal and axis of leaf $v$ \\
\addlinespace[4pt]
\multirow{3}{*}[0.8pt]{\rotatebox[origin=c]{90}{\fontsize{6}{6}\selectfont\textit{Meshing}}} & $\mathbf{p}_i$, $\mathbf{c}_k$ & Mesh vertex $i$, centroid of mesh element $k$ \\
 & $\mathbf{p}_{vw}$, $\mathbf{p}_{uvw}$ & New vertex on edge $E_{vw}$, on a corner \\
 & $\mathcal{N}(i)$ & Elements adjacent to vertex $i$ \\
\addlinespace[4pt]
\multirow{6}{*}[0.8pt]{\rotatebox[origin=c]{90}{\fontsize{6}{6}\selectfont\textit{Interference}}} & $F_A$, $F_B$ & Fields of the solids $A$ and $B$ \\
 & $\Omega$ & Search domain \\
 & $s$ & Final cell width of the octree \\
 & $L$ & Lipschitz bound \\
 & $\mathbf{x}_C$, $r_C$ & Center and half-diagonal of cell $C$ \\
 & $V_{AB}$, $D_{AB}$, $Q_{AB}$ & Integral term, deepest depth, combined metric \\
\addlinespace[3pt]
\bottomrule
\end{tabular*}
\end{table}

\end{document}